\documentclass[aps,prd,reprint,superscriptaddress,nofootinbib,amsmath,amssymb,floatfix]{revtex4-2}
\usepackage[T1]{fontenc}
\usepackage[utf8]{inputenc}
\usepackage{lmodern,microtype,bm,mathtools,mathrsfs}
\usepackage{booktabs,multirow}
\usepackage{graphicx,xcolor,tikz,pgfplots}
\pgfplotsset{compat=1.18}
\usetikzlibrary{arrows.meta,decorations.pathmorphing,calc,positioning}
\usepackage{hyperref}
\hypersetup{colorlinks=true,linkcolor=blue!40!black,citecolor=blue!40!black,urlcolor=blue!40!black,
 pdftitle={Genuine three-body spin-orbit response of three heavy quarks at order alpha-s cubed},
 pdfauthor={Angela Kim}}
\newcommand{\Sym}{\operatorname{Sym}}
\newcommand{\Asym}{\operatorname{Asym}}
\newcommand{\tr}{\operatorname{tr}}
\newcommand{\dd}{\mathrm d}
\newcommand{\ii}{\mathrm i}
\newcommand{\MM}{\mathcal M}
\newcommand{\bX}{\mathbf X}\newcommand{\bY}{\mathbf Y}\newcommand{\bP}{\mathbf P}\newcommand{\bN}{\mathbf N}
\newcommand{\bk}{\mathbf k}\newcommand{\bq}{\mathbf q}\newcommand{\bp}{\mathbf p}\newcommand{\br}{\mathbf r}\newcommand{\bs}{\mathbf s}\newcommand{\bl}{\boldsymbol\ell}
\newcommand{\intp}{\int\!\frac{\dd^3\ell}{(2\pi)^3}}

\allowdisplaybreaks[1]
\begin{document}
\title{Genuine three-body spin--orbit response of three heavy quarks at \texorpdfstring{$O(\alpha_s^3)$}{O(alpha-s cubed)}}
\author{Angela Kim}
\affiliation{Department of Mathematical Sciences, Seoul National University, Seoul 08826, Republic of Korea}
\affiliation{Department of Physics, Harvard University, Cambridge, Massachusetts 02138, USA}
\begin{abstract}
Three static color sources admit a spatially symmetric chromomagnetic--chromoelectric response that is absent from any sum of rotationally invariant two-body responses.
For three heavy quarks in a color singlet, we obtain the leading connected contribution at order $\alpha_s^3$ in terms of two closed momentum-space functions and calculate its dependence on the triangle shape in coordinate space.
The result agrees in Feynman and Coulomb gauges; an independent same-source calculation satisfies the symmetric Ward identity, and the antisymmetric row sum reproduces the derivative of the static three-body potential.
At an equilateral triangle, the symmetric response is approximately $0.20\alpha_s^2$ of the leading antisymmetric response, and its Euclidean definition gives a signed nonperturbative test of pairwise additivity.
\end{abstract}
\maketitle
\section{Introduction}
\label{sec:intro}
A system of three heavy sources admits spin-dependent tensors that are absent for an isolated pair. A rotationally invariant chromomagnetic--chromoelectric response depending on two positions is proportional to $f(r)[\boldsymbol r]_\times$ and is therefore antisymmetric in its spatial indices. A third position provides a second polar vector, which permits a symmetric pseudotensor. We calculate the leading connected coefficient of this tensor in QCD and define the corresponding Euclidean correlator.

The symmetric projection removes the additive pair contribution by symmetry. The nonadditivity of the static three-quark energy is established by lattice calculations and by the perturbative three-body potential~\cite{Takahashi,Static}. In the static energy, however, the connected term must be separated from a larger pair contribution. For an equilateral triangle of side $r$, the leading separation-dependent pair energy is $V_{\rm pair,eq}^{\rm LO}=-2\alpha_s/r$, whereas the corrected three-body term is $W_{123,\rm eq}^{(3)}\simeq-0.3442\alpha_s^3/r$~\cite{Static}. With source self-energies removed, the two relevant ratios are
\begin{equation}
 \frac{|W_{123,\rm eq}^{(3)}|}{|V_{\rm pair,eq}^{\rm LO}|}
 \simeq0.17\alpha_s^2,
 \qquad
 \frac{\|\Sym\MM_{ij}^{(6)}\|_F}{\|\MM_{ij}^{\rm LO}\|_F}
 \simeq0.20\alpha_s^2.
 \label{eq:staticresponsecomparison}
\end{equation}
The relative sizes are similar. The difference is that the symmetric response has zero additive pair contribution before fitting or subtracting a pair potential. It therefore probes nonadditivity directly in the spin-dependent sector. This cancellation concerns the mean signal. The statistical uncertainty depends on the covariance of the field-strength measurements, as discussed in Sec.~\ref{sec:feasibility}.

Wilson-loop definitions of spin-dependent interactions were developed in Refs.~\cite{EF,PV}, and their baryonic formulation was given in Refs.~\cite{BCP,BRV}. Reference~\cite{BRV} states that part of its derivation is based on the diploma thesis of R\"osch~\cite{RoeschThesis}. Simonov studied nonperturbative spin-dependent forces in a baryon using field correlators~\cite{Simonov}. Poincar\'e symmetry constrains a row sum of the spin--orbit coefficients, while leaving internal tensor functions undetermined~\cite{Gromes,BGV01,BGV03,Berwein}. We obtain two such functions and compare their values in Feynman and Coulomb gauges. We also calculate the same-source insertions independently. The antisymmetric row sum reproduces the derivative of the corrected static three-body potential~\cite{Static}, fixing the normalization relative to a known interaction. A nonoscillatory coordinate-space representation gives the shape dependence shown in Fig.~\ref{fig:shape}.

Pairwise additivity is tested here for response kernels in a fixed Wilson-source definition. Unitary transformations can redistribute strength between pair and three-body operators~\cite{PG,GKMV}. In a quark model, for example, a change of the pair interaction that preserves the meson spectrum can induce a connected three-quark term~\cite{BaekIso}. This freedom matters when relating a static three-body force~\cite{PPNP} to its relativistic completion~\cite{KF,Friar} and to spin--orbit couplings in baryon models~\cite{IK,CI,Ford}. Section~\ref{sec:matching} treats endpoint projection, local insertion terms, and ultrasoft power counting for the symmetric coefficient within the weak-coupling framework~\cite{PinedaReview}.

The Euclidean correlator is defined nonperturbatively, whereas the explicit $\alpha_s^3$ result applies at short distances. Existing field-strength measurements and gradient-flow matching provide methods for a lattice calculation~\cite{Koma,BW,SW}. We discuss the accessible distance window and a covariance estimate based on a pilot ensemble. The appendixes give the routed integrands and reduction formulas, with the lattice conventions in Appendix~\ref{app:lattice}.
\section{Wilson response and the symmetric tensor sector}
\label{sec:conventions}
We use $D_\mu=\partial_\mu+\ii gA_\mu$, metric $(+---)$, $\epsilon^{123}=+1$, $\mathbf S_i=\boldsymbol\sigma_i/2$, and
\begin{equation}
 \begin{gathered}
 U_i=P\exp\!\left[-\ii g\int\dd t\,A_0(\mathbf x_i,t)\right],\\
 e^{-\ii\omega t+\ii\mathbf p\cdot\mathbf x},\qquad
 \alpha_s=\frac{g^2}{4\pi}.
 \end{gathered}
\end{equation}
Spatial vectors and indices below denote Euclidean Cartesian components. We perform the Minkowski metric contractions before converting the external indices to this notation. This convention fixes the signs associated with lower spatial four-vector indices.

The color singlet is $\epsilon_{abc}/\sqrt6$, with $\tr(T^AT^B)=\delta^{AB}/2$. The baryonic Wilson network includes its singlet endpoint connectors. The connected normalized response is
\begin{equation}
 \MM_{ij}^{ab}=\ii\int_0^\infty\!\dd t\,t\,
 \langle\!\langle gB_i^a(t)\,gE_j^b(0)\rangle\!\rangle_c.
 \label{eq:BE}
\end{equation}
Equivalently, introduce matrix-valued insertions with scalar sources $\eta_i^a(t)$ and $\xi_j^b(t)$ inside the path-ordered baryonic network. If $\mathcal W[\eta,\xi]$ denotes its vacuum expectation value, normalized at zero sources, then
\begin{equation}
 \left.\frac{\delta^2\log\mathcal W}
 {\delta\eta_i^a(t)\delta\xi_j^b(0)}\right|_{\eta=\xi=0}
 =\langle\!\langle gB_i^a(t)gE_j^b(0)\rangle\!\rangle_c.
 \label{eq:sourcefunctional}
\end{equation}
The sources couple to $gB$ and $gE$ without an additional factor of $\ii$. Equation~\eqref{eq:sourcefunctional} fixes the source operator independently of later field redefinitions of the heavy-quark Hamiltonian. Local insertion renormalization is defined in the same prescription. Numerical comparisons use unrounded values. Refinement differences and floating-point residuals are consistency tests, rather than uniform error bounds.

We take the long-line limit at fixed insertion times before performing the response-time integral. The interior contribution is evaluated in dimensional continuation, with the same prescription used for momentum shifts and frequency derivatives. Endpoint projection, insertion renormalization, and the soft--ultrasoft separation are discussed in Sec.~\ref{sec:matching}. For a time-odd ordered kernel $\mathcal K$,
\begin{equation}
 \MM_{ij}=\left.\frac12\partial_\omega\widetilde{\mathcal K}_{ij}(\omega)\right|_{\omega=0}.
 \label{eq:moment}
\end{equation}
The potential expansion follows the Wilson-loop approach of Refs.~\cite{EF,PV,BRV}. The local spin--orbit term proportional to $c_S$ is spatially antisymmetric. In the Weyl-ordered Wilson matching convention,
\begin{equation}
 \begin{gathered}
 H_{\rm SO}=\sum_{ij}\frac{S_i^a}{2m_im_j}\{C_{ij}^{ab},p_j^b\},\\
 \Sym C_{ij}=2c_F^{(i)}\Sym\MM_{ij}.
 \end{gathered}
 \label{eq:H}
\end{equation}
The operation $\Sym$ acts on Cartesian indices only. To compare with a canonical boost representation, the Hamiltonian and boost generator must be transformed together~\cite{BGV01,BGV03,Berwein}. The coefficients quoted here refer to the Wilson-loop matching convention.

The source momenta entering $i,j,h$ are $\bX,\bY,-\bX-\bY$, respectively. Define
\begin{equation}
 \begin{gathered}
 \bP=\bX+\bY,\quad K=|\bX|,\quad Q=|\bY|,\quad R=|\bP|,\\
 \Sigma=K+Q+R,\qquad \bN=\bX\times\bY,\\
 d=\bX\cdot\bY=\frac{R^2-K^2-Q^2}{2}.
 \end{gathered}
 \label{eq:kin}
\end{equation}
Here $\Sigma$ is the momentum perimeter, $\mathbf S$ denotes spin, and $h$ labels the third source. We use $a\odot b=(a\otimes b+b\otimes a)/2$.

\subsection{Off-diagonal response}
For $i\ne j$ the connected three-source result is
\begin{equation}
 \Sym\widetilde\MM_{ij}^{(6)}
 =-\ii g^6\bN\odot(A_{\rm b}\bX+B_{\rm b}\bY),
 \label{eq:ab}
\end{equation}
with
\begin{align}
 A_{\rm b}&=\frac{K^2(Q+2R)+(K+Q)(Q+R)^2}
 {16K^3Q^2R^3\Sigma^2},\label{eq:A}\\
 B_{\rm b}&=\frac{K^2[3K^2+2(K+R)(Q+R)]\!+(Q-R)(Q+R)^3}
 {32K^3Q^3R^3\Sigma^2}.\label{eq:B}
\end{align}
The coefficient $A_{\rm b}$ is positive for nonzero $K,Q,R$, whereas $B_{\rm b}$ can have either sign. Since $\bX$ and $\bY$ are linearly independent at noncollinear momenta, Eq.~\eqref{eq:ab} is nonzero. Both coefficients are homogeneous of degree $-7$, and the full tensor has degree $-4$. The kernel is imaginary and odd under simultaneous momentum reversal, giving a real coordinate-space response.

\begin{figure}[t]
\centering
\includegraphics[width=.96\linewidth]{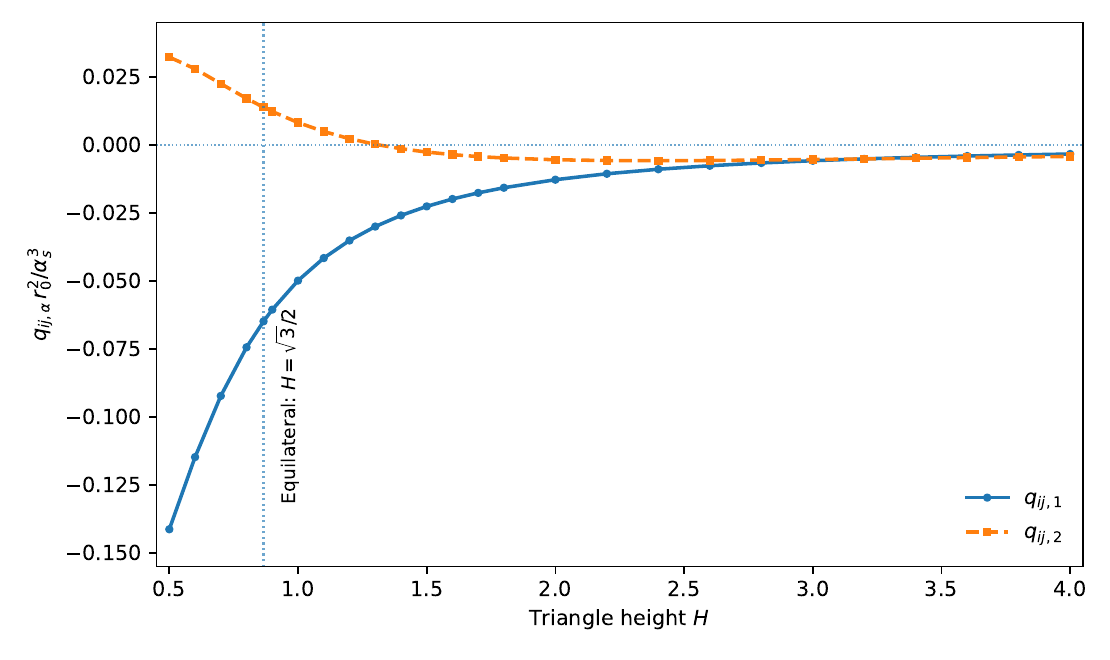}
\caption{Shape dependence of the leading three-source symmetric response. The source positions are $x_h/r_0=(0,0,0)$, $x_i/r_0=(1,0,0)$, and $x_j/r_0=(1/2,H,0)$. The two components are $q_{ij,1}=(\Sym\MM_{ij})_{zx}$ and $q_{ij,2}=(\Sym\MM_{ij})_{zy}$. Lines join 26 direct evaluations of the routed Schwinger integrals; the vertical line marks the equilateral geometry. The largest quadrature-refinement difference is $2.3\times10^{-7}$.}
\label{fig:shape}
\end{figure}
\subsection{Tensor basis and the common-boost constraint}
For two independent position vectors $\rho,\lambda$ and $n=\rho\times\lambda$, a parity-allowed Cartesian pseudotensor is a linear combination of
\begin{equation}
 [\rho]_\times,\qquad [\lambda]_\times,\qquad
 n\otimes\rho+\rho\otimes n,\qquad
 n\otimes\lambda+\lambda\otimes n.
 \label{eq:basis}
\end{equation}
The cross-product matrix is defined by $[a]_\times b=a\times b$. The first two tensors are antisymmetric; the other two are symmetric and traceless. The relation $n\otimes\rho-\rho\otimes n=[\rho\times n]_\times$ reduces the remaining apparent structures to this basis. Equivalently, reflection in the triangle plane permits only normal--in-plane components of an axial--polar response, with independent symmetric and antisymmetric combinations.
$n\otimes\rho-\rho\otimes n=[\rho\times n]_\times$ reduces the remaining apparent structures to this basis. Reflection in the triangle plane provides another way to see the counting: an axial--polar response has only the two normal--in-plane pairs of components, with independent symmetric and antisymmetric combinations.

In a canonical boost representation the spin term in the boost is
$K_{\rm spin}=-\sum_i S_i\times p_i/(2m_i)$ at the order needed here. The part of $[K,H]=\ii P_{\rm tot}$ linear in spin and independent of momentum gives
\begin{equation}
 \sum_j C_{ij}=-\frac12[\nabla_iV_0]_\times.
 \label{eq:Cward}
\end{equation}
In the same Wilson matching convention,
\begin{equation}
 C_{ij}=\delta_{ij}\frac{c_S^{(i)}}2[\nabla_iV_0]_\times
          +2c_F^{(i)}\MM_{ij},\qquad c_S^{(i)}=2c_F^{(i)}-1,
 \label{eq:fullC}
\end{equation}
so a common tilt of the three source contours gives
\begin{equation}
 \sum_j\MM_{ij}=-\frac12[\nabla_iV_0]_\times,
 \qquad \sum_j\Sym\MM_{ij}=0.
 \label{eq:Mward}
\end{equation}
The Hamiltonian and contour derivations give the same constraint when the boost and field conventions are matched consistently~\cite{BGV03,Berwein}. We use Eq.~\eqref{eq:Mward} to check the independently calculated diagonal contribution in Sec.~\ref{sec:diag}.

At one-gluon exchange the normalization is
\begin{equation}
 \begin{gathered}
 \MM_{ij}^{\rm LO}=-\frac12[\nabla_iV_{ij}^{\rm LO}]_\times,\\
 V_{ij}^{\rm LO}=-\frac{2\alpha_s}{3|x_i-x_j|},\qquad i\ne j.
 \end{gathered}
 \label{eq:LO}
\end{equation}
It is purely antisymmetric. Through order $g^4$, the three-line part of the logarithm of the regulated source network has connected color
$f^{ABC}T_1^AT_2^BT_3^C$. This includes the commutator generated by the two exchange orderings. The unique singlet obeys
\begin{equation}
 \begin{gathered}
 f^{ABC}T_1^AT_2^BT_3^C
 =\ii[T_1\!\cdot\!T_2,T_2\!\cdot\!T_3],\\
 f^{ABC}T_1^AT_2^BT_3^C|\mathbf1\rangle=0.
 \end{gathered}
\end{equation}
Connected-color exponentiation~\cite{Gardi}, together with field-insertion derivatives of the complete network~\cite{BCP}, removes the separated three-source response at this order. After endpoint projection, the remaining two-source term depends on one polar separation and is antisymmetric. The leading possible contribution to the symmetric three-source sector is therefore of order $g^6$.

\section{Diagram organization and the two-gauge comparison}
\label{sec:rules}
We use one set of conventions for all diagram classes. Spatial loop integrals have measure $\dd^3\ell/(2\pi)^3$, ordinary temporal vertices contribute $-\ii gT^A$, and the field insertions include the coupling $g$. Wilson-line ordering is retained through the singlet color projection and the subtraction of products in the logarithm.

For incoming external insertion momenta, define
\begin{equation}
 \Gamma_{\mu\nu\rho}(a,b,c)=
 g_{\mu\nu}(a-b)_\rho+g_{\nu\rho}(b-c)_\mu+g_{\rho\mu}(c-a)_\nu.
\end{equation}
With $D_\mu=\partial_\mu+\ii gA_\mu$, the action cubic vertex is $-gf\Gamma$. Reversing its momenta to the external-field routing gives $+gf\Gamma$. The quartic vertex in the same convention is
\begin{align}
 V_{\mu\nu\rho\sigma}^{abcd}=-\ii g^2\big[&f^{abe}f^{cde}(g_{\mu\rho}g_{\nu\sigma}-g_{\mu\sigma}g_{\nu\rho})\nonumber\\
 +&f^{ace}f^{bde}(g_{\mu\nu}g_{\rho\sigma}-g_{\mu\sigma}g_{\nu\rho})\nonumber\\
 +&f^{ade}f^{bce}(g_{\mu\nu}g_{\rho\sigma}-g_{\mu\rho}g_{\nu\sigma})\big].
 \label{eq:quarticrule}
\end{align}
In particular $V_{mn00}=+\ii g^2(C_t+C_u)\delta_{mn}$ after stripping the source generators. This relative sign is important for $B_{\rm b}$; its quartic projection onto $A_{\rm b}$ is zero.

The nonlinear insertions are
\begin{equation}
 E_{\rm NL}^{\beta}=g f^{ecd}T^eA_0^cA_\beta^d,
 \qquad B_{\rm NL}^{a}=\frac g2 f^{ebc}T^e\epsilon^{amn}A_m^bA_n^c.
 \label{eq:nonlinear}
\end{equation}
The two contractions of the magnetic fields cancel the explicit $1/2$ in $B_{\rm NL}$ when their roles are distinct. The response moment $1/2$ in Eq.~\eqref{eq:moment} remains.

\begin{figure*}[t]
\centering
\begin{tikzpicture}[x=.66cm,y=.65cm,gl/.style={decorate,decoration={snake,amplitude=.65mm,segment length=2.8mm}},src/.style={thick},ins/.style={fill=white,draw,rectangle,inner sep=1.7pt}]
\begin{scope}
\foreach \x/\lab in {0/i,2/j,4/h}{\draw[src] (\x,0)--(\x,4);\node[below] at(\x,0){$\lab$};}
\node[ins](b) at(0,3){$B$};\node[ins](e) at(2,1){$E$};
\coordinate (v1) at(.9,2.8);\coordinate(v2) at(2.7,2.2);
\draw[gl](b)--(v1);\draw[gl](v1)--(4,3.3);\draw[gl](v1)--(v2);\draw[gl](e)--(v2);\draw[gl](v2)--(4,1.3);
\fill(v1)circle(2pt);\fill(v2)circle(2pt);\node at(2,-1){(a) Four-field tree};
\end{scope}
\begin{scope}[xshift=4.0cm]
\foreach \x/\lab in {0/i,2/j,4/h}{\draw[src] (\x,0)--(\x,4);\node[below]at(\x,0){$\lab$};}
\node[ins](b) at(0,3){$B$};\node[ins](e) at(2,1){$E$};\coordinate(v)at(2,2.8);
\draw[gl](b)--(v);\draw[gl](e)--(v);\draw[gl](v)--(4,3.4);\fill(v)circle(2pt);
\draw[gl](0,1.7)--(2,1.7);\node at(2,-1){(b) Ordered exchange};
\end{scope}
\begin{scope}[xshift=8.0cm]
\foreach \x/\lab in {0/i,2/j,4/h}{\draw[src] (\x,0)--(\x,4);\node[below]at(\x,0){$\lab$};}
\node[ins](b) at(0,3.3){$B$};\node[ins](e) at(0,1){$E$};\coordinate(v1)at(1.2,3);\coordinate(v2)at(1.5,1.6);
\draw[gl](b)--(v1);\draw[gl](v1)--(2,3.5);\draw[gl](v1)--(v2);\draw[gl](e)--(v2);\draw[gl](v2)--(4,1.1);\fill(v1)circle(2pt);\fill(v2)circle(2pt);
\node at(2,-1){(c) Same-leg tree};
\end{scope}
\end{tikzpicture}
\caption{Representative bulk topologies. Vertical lines denote static sources, with time increasing upward. The routing and color tables determine the multiplicities and time-ordering weights of each topology.}
\label{fig:topology}
\end{figure*}
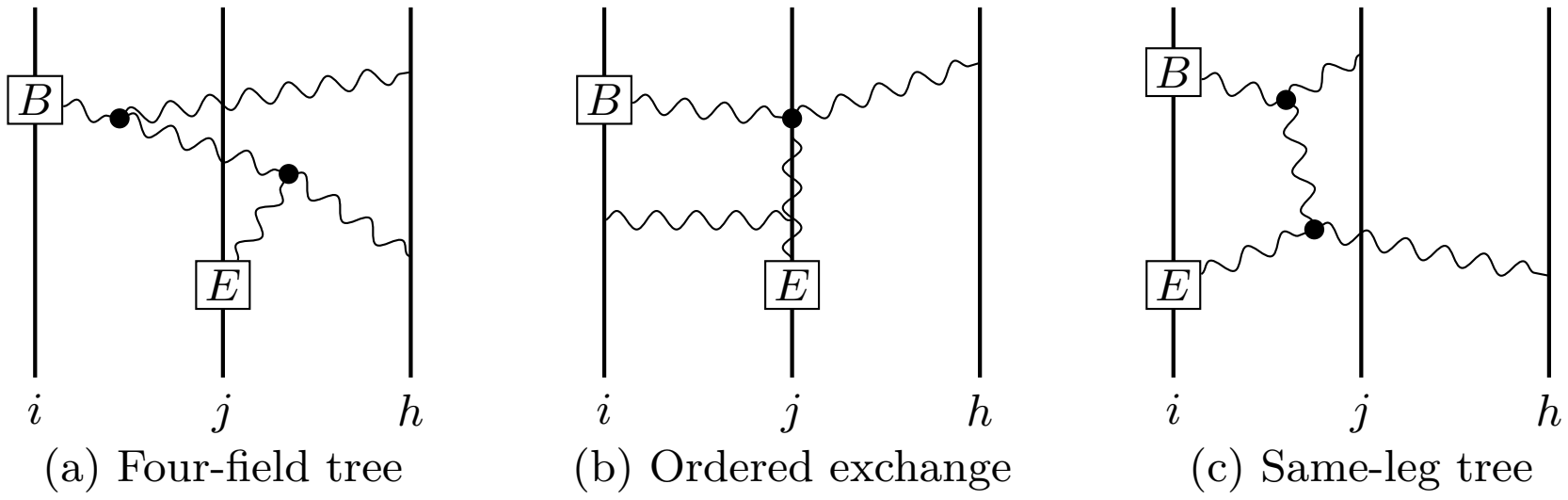

\subsection{Routed families and their sum}
The connected four-field trees have ordinary-vertex placements $(h,h)$, $(i,h)$, and $(j,h)$. The cubic-plus-exchange sector contains 24 source placements. Five contribute to the symmetric projection. Five have a cubic subdiagram on only two positions and vanish by their tensor structure; the others vanish by singlet color or by the subtraction of products in the logarithm. Appendix~\ref{app:feynman} lists all placements and their time-ordering factors.

The four-field and ordered families have opposite overall phases,
\begin{equation}
 \begin{aligned}
 \Sym\widetilde\MM_{4}&=-\ii g^6\bN\odot(A_4\bX+B_4\bY),\\
 \Sym\widetilde\MM_{T}&=+\ii g^6\bN\odot(A_T\bX+B_T\bY).
 \end{aligned}
\end{equation}
The five ordered terms reduce to
\begin{equation}
 A_T=\frac{1}{16K^3QR^3},\qquad
 B_T=\frac{K^2+3Q^2-3R^2}{32K^3Q^3R^3}.
\end{equation}
The combinations $A_4-A_T$ and $B_4-B_T$ give Eqs.~\eqref{eq:A} and \eqref{eq:B}. Propagator corrections to the lower-order antisymmetric response do not generate a symmetric tensor. Nonlinear insertions that vanish in the Feynman-gauge symmetric sector must be included in the Coulomb-gauge calculation.

\subsection{Independent Coulomb-gauge comparison}
\label{sec:gauge}
The propagators are
\begin{align}
 D_{\mu\nu}^F(k)&=\frac{-\ii g_{\mu\nu}}{k^2+\ii0},\\
 D_{00}^C(\omega,\bk)&=\frac{\ii}{\bk^2},\qquad D_{0m}^C=0,\nonumber\\
 D_{mn}^C(\omega,\bk)&=\frac{\ii(P_{\bk})_{mn}}{\omega^2-\bk^2+\ii0},\qquad
 P_v=1-\frac{vv^T}{v^2}.
\end{align}
The identity
\begin{equation}
 \Sym([\bk]_\times P_{\bq})=-\frac{(\bk\times\bq)\odot\bq}{q^2}
 \label{eq:proj}
\end{equation}
explains why a term antisymmetric in Feynman gauge can contribute in Coulomb gauge.

\subsection{Integral reduction and gauge cancellation}
Every numerator in Eqs.~\eqref{eq:dnt}--\eqref{eq:Bnl} is reduced to the basis
$\bN\odot\bX,\bN\odot\bY$. A massless scalar triangle with propagator powers $\nu=(\nu_1,\nu_2,\nu_3)$ obeys
\begin{equation}
 \begin{aligned}
 \sum_j\nu_j s_{ij}I(\nu+e_j)
 ={}&\left(\sum_j\nu_j-d_s\right)I(\nu)\\
 &+\sum_j\nu_j I(\nu+e_j-e_i).
 \end{aligned}
 \label{eq:ibp}
\end{equation}
where $d_s$ is the continued spatial dimension and $s_{ij}$ are squared differences of loop shifts. At $d_{\rm sp}=3$ the master triangle is
\begin{equation}
 I(1,1,1)=\frac1{8\sqrt{s_{12}s_{13}s_{23}}}.
\end{equation}
Bubbles are evaluated by their gamma-function representation, and scaleless tadpoles vanish. Polynomial numerator powers are retained when a propagator is canceled. This avoids assigning independent prescriptions to conditionally convergent pieces.

Reduction of the routed integrals gives the analytic family coefficients in Appendix~\ref{app:gauge}. Their sum is the identity
\begin{equation}
 \delta A=0,\qquad\delta B=0,\qquad
 \Sym\widetilde\MM^{C}_{ij}=\Sym\widetilde\MM^{F}_{ij}.
 \label{eq:gaugeidentity}
\end{equation}
The numerator construction and loop reduction are performed independently of the Ward identity. Equation~\eqref{eq:gaugeidentity} holds as a rational-function identity for generic noncollinear momenta.

An independent Feynman-parameter integration gives residuals $(-1.2\times10^{-15},-4.4\times10^{-15})$ at $X=(1,0,0)$, $Y=(0,1,0)$, and $(-1.3\times10^{-14},1.7\times10^{-15})$ at $X=(1,0,0)$, $Y=(0.4,1.1,0)$. The individual contributions at the first point are listed in Table~\ref{tab:gauge}.
$(-1.2\times10^{-15},-4.4\times10^{-15})$ at this point and
$(-1.3\times10^{-14},1.7\times10^{-15})$ at
$X=(1,0,0)$, $Y=(0.4,1.1,0)$. Table~\ref{tab:gauge} gives a numerical example of the family-by-family cancellation.

The routed numerators are given in Appendix~\ref{app:gauge}. The gauge comparison and the inhomogeneous Ward identity in Sec.~\ref{sec:static} check the source ordering, relative signs, and normalization. Appendix~\ref{app:lowerorder} gives a further check using the fermion-loop correction to the two-body propagator.
\section{Independent same-source response and the symmetric Ward row}
\label{sec:diag}
For the diagonal response, $B_i(t)$ and $E_i(0)$ lie on the same source. We evaluate its diagrams with their own routing and time-ordering weights, and compare the resulting sum with the off-diagonal response.

\subsection{Direct result and Ward identity}
Equations~\eqref{eq:diagtree}--\eqref{eq:diagih}, reduced using Eq.~\eqref{eq:ibp}, give
\begin{equation}
 \begin{gathered}
 \Sym\widetilde\MM_{ii}^{(6)}
 =+\ii g^6D_{\rm b}\,\bN\odot(\bN\times\bX),\\
 D_{\rm b}=\frac{\Sigma^2+2K^2}{16K^3Q^3R^3\Sigma^2}.
 \end{gathered}
 \label{eq:diagresult}
\end{equation}
Equivalently the two reduced coefficients in the $+\ii g^6$ convention are $(-dD_{\rm b},K^2D_{\rm b})$. The vector $\bN\times\bX=K^2\bY-d\bX$ is orthogonal to $\bX$.

To compare with the off-diagonal calculation, express the $ih$ term in the same total source momenta:
\begin{equation}
 \begin{aligned}
 \Sym\widetilde\MM_{ih}^{(6)}
 ={}&+\ii g^6\bN\odot
 \Big\{\big[A_{\rm b}(K,R,Q)\\
 &-B_{\rm b}(K,R,Q)\big]\bX
 -B_{\rm b}(K,R,Q)\bY\Big\}.
 \end{aligned}
\end{equation}
Substituting the independently calculated diagonal gives
\begin{equation}
 \Sym\big(\widetilde\MM_{ii}^{(6)}+
 \widetilde\MM_{ij}^{(6)}+\widetilde\MM_{ih}^{(6)}\big)=0.
 \label{eq:wardclosed}
\end{equation}
Since the diagonal term follows from Eqs.~\eqref{eq:diagtree}--\eqref{eq:diagih}, Eq.~\eqref{eq:wardclosed} is a check between separately evaluated insertion sectors.

\begin{table*}[t]\centering\small
\caption{Independent parameter-integral check of the same-source symmetric coefficients. The last column gives the largest absolute difference from the analytic reduction.}\label{tab:diagonalcheck}
\begin{tabular}{@{}lll@{}}\toprule
Momenta $X,Y$ & Direct $(A_{ii},B_{ii})$ & Largest numerical difference\\\midrule
$(1,0,0),(0,1,0)$ & $(0,\,0.0258883)$ & $1.7\times10^{-15}$\\
$(1,0,0),(0.4,1.1,0)$ & $(-0.00311622,\,0.00779054)$ & $8.6\times10^{-16}$\\\bottomrule
\end{tabular}\end{table*}
Table~\ref{tab:diagonalcheck} compares a two-dimensional parameter integral of the diagonal terms with their analytic reduction. The antisymmetric row sum is considered in Sec.~\ref{sec:static}.

Appendix~\ref{app:diag} gives the same-source tree and ordered integrands, together with their separate analytic coefficients.
\section{Antisymmetric response and the inhomogeneous Ward identity}
\label{sec:static}
The symmetric identity tests a homogeneous relation. An independent normalization test is supplied by the antisymmetric connected row,
\begin{equation}
 \sum_{s=i,j,h}\MM_{is}^{[123]}=-\frac12[\nabla_iW_{123}]_\times.
 \label{eq:staticWard}
\end{equation}
We calculate the left-hand side from field-insertion diagrams in Feynman gauge and compare it with the corrected static potential of Ref.~\cite{Static}. The diagonal insertion and all contributing diagram classes are evaluated before this comparison.

\subsection{Exact reduction and the independent row}
All routed integrals reduce to the three-dimensional scalar triangle, the bubble, and their raised-power continuations. With $X+Y=P$ the basic integrals are
\begin{equation}
 \begin{gathered}
 \intp\frac{1}{\ell^2(\ell+X)^2(\ell+P)^2}=\frac1{8KQR},\\
 \intp\frac{1}{\ell^2(\ell+q)^2}=\frac1{8|q|}.
 \end{gathered}
 \label{eq:axmasters}
\end{equation}
Before setting $d_{\rm sp}=3$, the two-denominator integral is
\begin{equation}
 \begin{aligned}
 I_{mn}(q^2)&=\frac{(q^2)^{d_{\rm sp}/2-m-n}\Gamma(m+n-d_{\rm sp}/2)}{(4\pi)^{d_{\rm sp}/2}\Gamma(m)\Gamma(n)}\\
 &\quad\times\frac{\Gamma(d_{\rm sp}/2-m)\Gamma(d_{\rm sp}/2-n)}{\Gamma(d_{\rm sp}-m-n)}.
 \end{aligned}
 \label{eq:continuedbubble}
\end{equation}
Integration by parts in the same dimensional continuation gives the raised-power triangles. At nonzero external momentum, $I_{12}=0$ for $d_{\rm sp}=3$. Momentum shifts are performed before removing the regulator, since the corresponding massless integrand is not absolutely integrable.

Define three scalar combinations,
\begin{align}
 \mathcal D&=K^3Q^3R^3,\qquad d=\bX\cdot\bY,\nonumber\\
 \mathcal G&=K^2Q^2-d^2=|\bN|^2,\nonumber\\
 \mathcal T&=2(K^4+Q^4+R^4)-\!\sum_{\mathrm{sym}}K^3Q\nonumber\\
 &\quad-2(K^2Q^2+K^2R^2+Q^2R^2)+KQR\Sigma.
 \label{eq:wardpolys}
\end{align}
The symmetric sum contains $K^3Q,K^3R,Q^3K,Q^3R,R^3K,R^3Q$. We denote by a row sum the sum over electric sources $i,j,h$ at fixed magnetic source $i$. Reduction of the routed integrals in Appendix~\ref{app:antisymmetric} gives
\begin{align}
 \mathcal R_{\rm tree+quartic}
   &=-\frac{\ii g^6\mathcal T}{32\mathcal D}[\bX]_\times,\nonumber\\
 \mathcal R_{\rm ordered}+\mathcal R_{{\rm NL},c}&=0,\nonumber\\
 \mathcal R_G+\mathcal R_{E_{\rm NL},G}
   &=-\frac{\ii g^6\mathcal G}{16\mathcal D}[\bX]_\times.
 \label{eq:familyrows}
\end{align}
The second line combines both electric-insertion placements in the ordered graphs with the nonlinear cubic-plus-pair terms. Individual classes can have axial components transverse to $X$; these components cancel in the combinations shown.

Adding the three contributions gives
\begin{equation}
 \sum_{s=i,j,h}\Asym\widetilde\MM_{is}^{(6)}
 =-\frac{\ii g^6\mathcal P(K,Q,R)}{64\mathcal D}[\bX]_\times,
 \label{eq:rowindependent}
\end{equation}
where
\begin{align}
 \mathcal P={}&3(K^4+Q^4+R^4)-2\!\sum_{\mathrm{sym}}K^3Q\nonumber\\
 &-2(K^2Q^2+K^2R^2+Q^2R^2)+2KQR\Sigma\nonumber\\
 & =2\mathcal T+4\mathcal G.
 \label{eq:Ppoly}
\end{align}
The Gram-determinant term identifies the Gaussian contribution. Omitting this class leaves a residual $\ii g^6\mathcal G[\bX]_\times/(16\mathcal D)$. Its nonpolynomial momentum dependence excludes an interpretation as a local contact term. This contribution is therefore required by the inhomogeneous Ward identity, although it is absent from the symmetric projection.

\subsection{Comparison with the corrected static three-source potential}
The static calculation provides an independent right-hand side. Expressed in the present source momenta, Eqs.~(54)--(56) of Ref.~\cite{Static} give, for one choice of repeated source,
\begin{equation}
 \begin{aligned}
 w_H(k;q,r)&=\frac{3k^2-2k(q+r)-(q-r)^2}{32kq^3r^3},\\
 \frac{\widetilde W_{123}^{(6)}}{g^6}
 &=w_H(K;Q,R)+w_H(Q;K,R)\\
 &\quad+w_H(R;K,Q).
 \end{aligned}
 \label{eq:staticmomentum}
\end{equation}
Here the singlet color is $f_H=-1/2$ and the Fourier phase is that of Sec.~\ref{sec:conventions}. Adding the three terms yields
\begin{equation}
 \widetilde W_{123}^{(6)}=\frac{g^6\mathcal P}{32\mathcal D}.
 \label{eq:staticP}
\end{equation}
Combining the independently calculated Eq.~\eqref{eq:rowindependent} with Eq.~\eqref{eq:staticP}, and the symmetric identity of Sec.~\ref{sec:diag}, establishes
\begin{equation}
 \sum_{s=i,j,h}\widetilde\MM_{is}^{(6),[123]}
       +\frac{\ii}{2}[\bX]_\times\widetilde W_{123}^{(6)}=0.
 \label{eq:fullwardchecked}
\end{equation}
Equation~\eqref{eq:fullwardchecked} holds identically at generic noncollinear momenta. It fixes the bulk-response normalization relative to the static force and complements the one-gluon normalization and the symmetric two-gauge comparison.

We use the corrected source sum of Ref.~\cite{Static}. Its original Eq.~(56) contained a factor-of-two error; the corrected Eq.~(57) reads
\begin{equation}
 W_{123}^{(3)}(r,\theta)=\frac12f_H\frac{\alpha_s^3}{r}c_H(\theta),
 \qquad f_H=-\frac12.
 \label{eq:staticnorm}
\end{equation}
Consequently the equilateral value is
\begin{equation}
 c_H(\pi/3)\simeq1.37666,\qquad
 W_{\rm eq}^{(3)}\simeq-0.344166\,\frac{\alpha_s^3}{r}.
 \label{eq:staticvalue}
\end{equation}
This agrees with $c_H\simeq1.377$ quoted in Ref.~\cite{Static}, with the corrected normalization.

\subsection{Regulated numerical comparison}
For an independent numerical check, we integrate the routed axial numerators in Eqs.~\eqref{eq:fulltreepref}, \eqref{eq:orderedfull}, \eqref{eq:NLfull}, \eqref{eq:Gmaster}, and \eqref{eq:ENGmaster}. Each propagator denominator is assigned the same positive mass $\mu$. At finite $\mu$, we retain the tadpoles and self-exchange terms in Table~\ref{tab:gausstime}, including those that vanish in dimensional continuation. They cancel power singularities as $\mu\to0$. Here $\mu$ is an integration regulator, not a gauge-invariant gluon mass.

After Feynman parameterization, all loop-polynomial moments are integrated by Gaussian contractions. Sine-squared interval maps and six triangle charts give nonoscillatory parameter integrals. For $X=(1,0,0)$ and $Y=(0.4,1.1,0)$, write the row as $\ii g^6\{u_X[X]_\times+u_Y[Y]_\times\}$. Its continued massless value is
\begin{equation}
 (u_X,u_Y)\simeq(0.0031777104,0).
 \label{eq:masslesstest}
\end{equation}
Table~\ref{tab:masscheck} gives the mass-regulated sequence. At the smallest mass, increasing the quadrature order from 512 to 640 changes $u_X$ by $1.4\times10^{-10}$. The resolution is important because large terms cancel: at $\mu=0.0025$, the linear Gaussian and self-exchange coefficients are approximately $+5.0692$ and $-5.0756$, while their full row sum is approximately $0.003176$.

\begin{table*}[t]\centering\small
\begin{tabular}{rrrr}\toprule
$\mu$ & Quadrature order & $u_X(\mu)-u_X(0)$ & $|u_Y(\mu)|$\\\midrule
$0.02$ & $320$ & $-1.43627\times10^{-5}$ & $5.3\times10^{-16}$\\
$0.01$ & $320$ & $-7.56782\times10^{-6}$ & $1.1\times10^{-14}$\\
$0.005$ & $320$ & $-3.88472\times10^{-6}$ & $2.1\times10^{-13}$\\
$0.0025$ & $320$ & $-1.96805\times10^{-6}$ & $2.3\times10^{-12}$\\
$0.00125$ & $640$ & $-9.90552\times10^{-7}$ & $5.1\times10^{-12}$\\\bottomrule
\end{tabular}
\caption{Common-mass parameter integrals approaching the massless row sum, with $|X|=1$. A quadratic extrapolation of the last three points differs from Eq.~\eqref{eq:masslesstest} by $2.9\times10^{-10}$.}
\label{tab:masscheck}
\end{table*}

\subsection{Coordinate-space force normalization}
For an independent coordinate-space representation of the static side, let $a=x_1-x_2$, $b=x_1-x_3$, and $c=x_2-x_3$. The corrected sum is
\begin{equation}
 W_{123}=V_H(b,c)+V_H(a,-c)+V_H(-b,-a).
\end{equation}
With $L=xa-yb$, $\mathcal L=|L|$, and
$\mu_{xy}=|a|\sqrt{x(1-x)}+|b|\sqrt{y(1-y)}$, Appendix B of Ref.~\cite{Static} gives
\begin{equation}
 \begin{aligned}
 V_H(a,b)&=\frac{f_H\alpha_s^3}{\pi}\int_0^1\!\dd x\dd y\,
 \frac{\hat a_m\hat b_n}{\mathcal L}\\
 &\quad\times\bigg\{\delta_{mn}
 \bigg[\left(1-\frac{\mu_{xy}^2}{\mathcal L^2}\right)\arctan\frac{\mathcal L}{\mu_{xy}}\\
 &\hspace{39mm}+\frac{\mu_{xy}}{\mathcal L}\bigg]\\
 &\qquad+\hat L_m\hat L_n\bigg[\left(1+\frac{3\mu_{xy}^2}{\mathcal L^2}\right)\arctan\frac{\mathcal L}{\mu_{xy}}\\
 &\hspace{39mm}-\frac{3\mu_{xy}}{\mathcal L}\bigg]\bigg\}.
 \end{aligned}
 \label{eq:B3}
\end{equation}
We use sine-squared integration variables and a small-$\mathcal L/\mu_{xy}$ expansion near the endpoints. The force is obtained by differentiating the parameter integrand analytically, including the unit vectors and $\mu_{xy}$. Translation invariance requires $\sum_i\nabla_iW=0$, and homogeneity requires $\sum_i x_i\cdot\nabla_iW=-W$.

In the coordinates of Eq.~\eqref{eq:geometry}, the equilateral force is
\begin{equation}
 \frac{r_0^2}{\alpha_s^3}\nabla_iW
  \simeq(0.172083,-0.0993522,0).
 \label{eq:forceeq}
\end{equation}
Thus the independently established momentum-space identity implies the coordinate-space row axial vector $(-0.0860416,0.0496761,0)\alpha_s^3/r_0^2$. For the scalene geometry $x_h=0$, $x_i=(1,0,0)r_0$, $x_j=(0.4,1.1,0)r_0$, the corresponding values are
\begin{align}
 \frac{r_0}{\alpha_s^3}W&\simeq-0.296139,\nonumber\\
 \frac{r_0^2}{\alpha_s^3}\nabla_iW
  &\simeq(0.101229,-0.109832,0).
 \label{eq:forcescalene}
\end{align}
At these points, the analytic gradients satisfy the translation and homogeneity identities to $10^{-15}$ and agree with a five-point finite difference within $8\times10^{-13}$. The coordinate-space row values follow from Eq.~\eqref{eq:fullwardchecked} and the independently evaluated static force.

This calculation establishes the nonlocal three-source bulk Ward identity at order $g^6$. The result is defined at generic nonzero $X,Y,P$. The treatment of local insertion terms, endpoints, and ultrasoft contributions for the symmetric coefficient is given in Sec.~\ref{sec:matching}.

\section{Coordinate-space representation and triangle benchmarks}
\label{sec:coordinate}
Let $\br=x_i-x_h$ and $\bs=x_j-x_h$. The inverse transform convention is
\begin{equation}
 \MM(\br,\bs)=\int\frac{\dd^3X\dd^3Y}{(2\pi)^6}
 e^{\ii\bX\cdot\br+\ii\bY\cdot\bs}\widetilde\MM(\bX,\bY).
 \label{eq:invFT}
\end{equation}
The infrared behavior is integrable at noncoincident geometry. At large common momentum, however, the degree-$-4$ kernel in six dimensions has absolute radial behavior $\int^\Lambda\lambda\,\dd\lambda$. We therefore define the transform as a regulated Fourier distribution and perform the Gaussian integrations before removing the regulator.

\subsection{Geometry, projections, and values}
Use a fixed reference length $r_0$ and positions
\begin{equation}
 x_h=(0,0,0),\quad x_i=(r_0,0,0),\quad
 x_j=(r_0/2,Hr_0,0).
 \label{eq:geometry}
\end{equation}
Let $(e_1,e_2,e_3)=(\hat x,\hat y,\hat z)$ and define
\begin{equation}
 q_{ij,\alpha}=e_3^T\Sym\MM_{ij}e_\alpha,\qquad \alpha=1,2.
\end{equation}
The normal is $+\hat z$, and the source ordering is fixed as in Eq.~\eqref{eq:geometry}. Figure~\ref{fig:shape} shows that $q_{ij,1}$ is negative over the sampled interval $0.5\le H\le4$, while $q_{ij,2}$ changes sign between $H=1.3$ and $1.4$. The same routed kernels give the values in Table~\ref{tab:coord}.

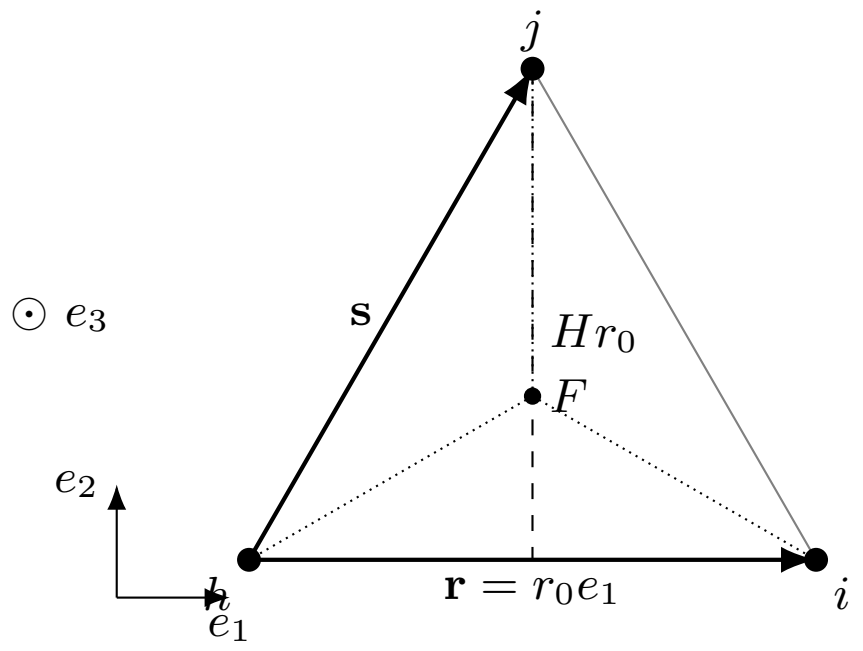
\begin{figure}[ht]\centering
\begin{tikzpicture}[scale=1.25,>=Latex]
\coordinate(h)at(0,0);\coordinate(i)at(3,0);\coordinate(j)at(1.5,2.598);
\draw[gray](h)--(i)--(j)--cycle;
\draw[->,thick](h)--node[below]{$\br=r_0e_1$}(i);
\draw[->,thick](h)--node[left]{$\bs$}(j);
\draw[dashed](j)--(1.5,0);\node[right]at(1.5,1.2){$Hr_0$};
\fill(h)circle(1.8pt)node[below left]{$h$};\fill(i)circle(1.8pt)node[below right]{$i$};\fill(j)circle(1.8pt)node[above]{$j$};
\draw[->](-.7,-.2)--(-.1,-.2)node[below]{$e_1$};\draw[->](-.7,-.2)--(-.7,.4)node[left]{$e_2$};
\node at(-1.0,1.3){$\odot\ e_3$};
\coordinate(f)at(1.5,.866);\draw[densely dotted](f)--(h);\draw[densely dotted](f)--(i);\draw[densely dotted](f)--(j);\fill(f)circle(1.3pt)node[right]{$F$};
\end{tikzpicture}
\caption{Coordinate convention for the equilateral geometry, $H=\sqrt3/2$. The point $F$ is the Fermat point. The dotted segments indicate the corresponding Y-junction geometry.}
\end{figure}

\begin{table*}[t]\centering
\begin{tabular}{@{}lrrl@{}}\toprule
$H$ & $q_{ij,1}r_0^2/\alpha_s^3$ & $q_{ij,2}r_0^2/\alpha_s^3$ & Refinement change\\\midrule
$0.5$ & $-0.141281$ & $+0.0322796$ & $4.0\times10^{-11}$ $(12\to18)$\\
$\sqrt3/2$ & $-0.0648591$ & $+0.0138333$ & $1.5\times10^{-10}$ $(10\to18)$\\
$2$ & $-0.0127830$ & $-0.00545616$ & $1.2\times10^{-9}$ $(12\to18)$\\
$4$ & $-0.00334261$ & $-0.00421982$ & $3.3\times10^{-8}$ $(12\to18)$\\\bottomrule
\end{tabular}
\caption{Coordinate-space values from Eq.~\eqref{eq:Schwinger}. The last column gives the change under the indicated quadrature refinement. Increasing $H$ moves the electric source away from the fixed $ih$ pair.}
\label{tab:coord}
\end{table*}
At the equilateral point the tensor can equivalently be written
\begin{equation}
 \begin{gathered}
 \frac{\Sym\MM_{ij}}{\alpha_s^3}
 =(\br\times\bs)\odot(F_r\br+F_s\bs),\\
 r_0^5F_r\simeq-0.168230,\qquad r_0^5F_s\simeq0.0368887.
 \end{gathered}
\end{equation}
The leading antisymmetric pair response in our convention is
\begin{equation}
 \MM_{ij}^{\rm LO}=-\frac{\alpha_s}{3}\frac{[x_i-x_j]_\times}{|x_i-x_j|^3}.
\end{equation}
Consequently the Frobenius-norm ratio at an equilateral triangle is
\begin{equation}
 \frac{\|\Sym\MM_{ij}^{(6)}\|_F}{\|\MM_{ij}^{\rm LO}\|_F}
 \simeq0.20\,\alpha_s^2.
 \label{eq:size}
\end{equation}
Table~\ref{tab:precisionratios} gives the coefficient before rounding. The ratio compares response tensors in the Wilson-loop scheme. A baryon energy shift also requires the wave functions, masses, spin recoupling, and all operators at the same order. The coordinate coefficient scales as $r_0^{-2}$ and gives the expected $1/(m^2r_0^3)$ spin--orbit scale when combined with momentum in Eq.~\eqref{eq:H}.

\subsection{An independent coordinate-space diagonal check}
We also apply the Schwinger representation directly to the four same-source terms in Appendix~\ref{app:diag}. Define
\begin{equation}
 \frac{\Sym\MM_{ij}(r,s)}{\alpha_s^3}
 =(r\times s)\odot\big[F_{ij,r}(r,s)r+F_{ij,s}(r,s)s\big].
 \label{eq:coordinateF}
\end{equation}
For $\MM_{ih}$ the coordinate arguments of the off-diagonal formula are
$(r-s,-s)$. Its coefficients in the common $(r,s)$ basis are therefore
$(-F'_{r},F'_{r}+F'_{s})$. Integrating these two off-diagonal sets and the independent diagonal set gives the comparison in Table~\ref{tab:coordward}.

\begin{table*}[t]\centering\small
\begin{tabular}{@{}lrrr@{}}\toprule
$r/r_0=(1,0,0)$; $s/r_0$ & $q_{ii,1}r_0^2/\alpha_s^3$ & $q_{ii,2}r_0^2/\alpha_s^3$ & Largest row residual\\\midrule
$(1/2,\sqrt3/2,0)$ & $0.0204496$ & $0.0354198$ & $1.2\times10^{-15}$\\
$(0.3,0.9,0)$ & $0.00182398$ & $0.0309267$ & $1.5\times10^{-15}$\\\bottomrule
\end{tabular}
\caption{Direct coordinate-space integration of the same-source components. The last column gives the largest component of $\Sym(\MM_{ii}+\MM_{ij}+\MM_{ih})r_0^2/\alpha_s^3$. Each term is integrated with 12-point Gauss--Legendre quadrature in every sector coordinate. The residual tests agreement between the insertion sectors.}
\label{tab:coordward}
\end{table*}
The equilateral diagonal has two nonzero normal--in-plane components. This is consistent with its transverse momentum-space form because Fourier transformation and Cartesian projection are distinct operations. Both coordinate-space geometries satisfy the independently evaluated row identity.

\subsection{The distant-source limit}
At fixed $\mathbf r=\mathbf x_i-\mathbf x_h$ and $d_s=|\mathbf s|\gg|\mathbf r|$, the leading fixed-order coefficient is
\begin{equation}
 \Sym\MM_{ij}(\mathbf r,\mathbf s)
 =-\frac{\alpha_s^3}{8d_s^2}
 (\hat r\times\hat s)\odot(\hat r+3\hat s)+o(d_s^{-2}).
 \label{eq:cluster_main}
\end{equation}
Appendix~\ref{app:coordinate} gives the momentum-region derivation and numerical approach to this limit. It is a geometric limit of the fixed-order kernel; a perturbative physical application requires $|r|\ll d_s\ll\Lambda_{\rm QCD}^{-1}$ and control of large scale-ratio logarithms.
\section{Matching the noncoincident symmetric coefficient}
\label{sec:matching}
The exact static-source response contains both soft and ultrasoft contributions, whereas the potential coefficient is defined by soft matching~\cite{PPS}. We consider the symmetric component in Eqs.~\eqref{eq:ab}--\eqref{eq:B} at zero temperature, using separated sources, dimensional continuation, and the singlet--octet multipole expansion. All separations are of order $r$, with
\begin{equation}
 m_i\gg r^{-1}\gg \Delta_{\lambda}\sim\alpha_s/r\gg\Lambda_{\rm QCD}.
 \label{eq:matchinghierarchy}
\end{equation}
The last inequality permits a perturbative treatment of the ultrasoft scale. The Euclidean observable itself is defined without this restriction.

\subsection{Endpoint projection and the order of limits}
Let $|\Phi_{\rm in}\rangle,|\Phi_{\rm out}\rangle$ be the states created by the spatial connectors. Both must have nonzero overlap with the same static singlet ground state. At a fixed regulator define $H'=H_g-E_0$ and a buffer $b$ between each field insertion and its adjacent endpoint. Before connected subtraction, the normalized correlator is
\begin{equation}
 C_b^{ab}(\tau)=
 \frac{\langle\Phi_{\rm out}|e^{-bH'}g\mathbb B_i^a
 e^{-\tau H'}g\mathbb E_j^b e^{-bH'}|\Phi_{\rm in}\rangle}
 {\langle\Phi_{\rm out}|e^{-(2b+\tau)H'}|\Phi_{\rm in}\rangle}.
 \label{eq:buffer}
\end{equation}
Writing $e^{-bH'}=P_0+Q_0e^{-bH'}$ shows that the product of endpoint overlaps cancels. With a finite-volume gap $\delta>0$, the correction on every bounded interval $0\leq\tau\leq\tau_c$ is $O(e^{-\delta b})$ for insertions with finite regulated spectral moments. The connected subtraction has the same limit. Thus the prescription is
\begin{equation}
 \MM=\lim_{\tau_c\to\infty}\int_0^{\tau_c}\dd\tau\,\tau\,
 \lim_{b\to\infty}\mathcal I[C_b(\tau)],
 \label{eq:orderedlimits}
\end{equation}
where $\mathcal I$ is the continuation and ordering combination in Eq.~\eqref{eq:estimator}. The endpoint overlaps cancel before the response-time cutoff is removed. One may retain finite volume during ground-state projection; in a gapless continuum, the corresponding condition is spectral decay. In perturbation theory, connected logarithms and iteration subtractions implement this normalization. The order of limits in Eq.~\eqref{eq:orderedlimits} is kept throughout.

\subsection{Local terms for separated insertions}
For $i\ne j$ and $r_{ij}>0$, the insertion points are spatially separated at equal time. Local equal-time commutators and insertion-product counterterms have support on $\delta^{(3)}(\boldsymbol x_i-\boldsymbol x_j)$ or its derivatives and hence vanish in this domain. Singularities on one line renormalize the individual current. Endpoint and intersection counterterms lie outside the interior support in Eq.~\eqref{eq:buffer}. A finite term that is instantaneous in time but nonlocal in the source positions is different: it remains part of the soft matching calculation and is retained in the regulated frequency expansion.

For a straight static line the leading magnetic and force insertions renormalize through their local auxiliary-field currents~\cite{BW}. Hence, in this domain,
\begin{equation}
 (\Sym\MM_{ij})_R=Z_BZ_E(\Sym\MM_{ij})_{\rm bare}.
 \label{eq:localZ}
\end{equation}
The factors $Z_B,Z_E$ convert bare insertions to the chosen renormalized convention. Their $O(\alpha_s)$ terms first affect the symmetric response at $\alpha_s^4$, since this response vanishes at $g^2$ and $g^4$. The local $c_S$ term in Eq.~\eqref{eq:fullC} is antisymmetric. Four-heavy-quark contact operators have coincident-pair support, and six-heavy-quark operators first occur at $1/m^5$~\cite{BRV}. These statements apply away from the coincidence surfaces.

\subsection{Ultrasoft source operators at order \texorpdfstring{$\alpha_s^3$}{alpha-s cubed}}
For the static singlet energy, the leading ultrasoft term scales as $\delta E^{\rm us}_{\rm static}\sim\alpha_s r^2\Delta^3=O(\alpha_s^4/r)$. It produces a potential logarithm of order $\alpha_s^4\ln\mu$ and a static-energy logarithm of order $\alpha_s^4\ln\alpha_s$~\cite{BKV}. Dimensional counting permits a $BE$ response of order $\alpha_s\Delta^2=O(\alpha_s^3/r^2)$. Its absence must therefore be established from the source structure and angular integral, rather than inferred from the static energy.

Choose the multipole origin at $\boldsymbol x_i$, the magnetic source. To leading order the singlet--octet interaction is a sum of electric dipoles,
\begin{equation}
 H_{E1}=\sum_\lambda\bigl[S^\dagger d_\lambda^c(q)gE_c^A(\boldsymbol x_i)
 O_\lambda^A+\mathrm{h.c.}\bigr],\qquad d_\lambda=O(r).
 \label{eq:sourceEFT}
\end{equation}
The two octet channels can mix, so the propagator is a matrix function of their gaps. The leading magnetic source couples to $gB^a(\boldsymbol x_i)$ through color-transition matrices. Differentiating the static Hamiltonian and Eq.~\eqref{eq:sourceEFT} with respect to $q_j^b$ gives the electric source. The derivative acts on the dipoles, the gap matrix, and the basis connection if a position-dependent octet basis is used. These terms are included together with the direct $BE$ insertion~\cite{BRV,BKV}.

Every potentially order-$\alpha_s^3/r^2$ ultrasoft term then contains one free $BE$ contraction at a common multipole point. Its Cartesian factor is
\begin{equation}
 \int\frac{\dd^{d_s}k}{(2\pi)^{d_s}}\,
 \epsilon^{ac\ell}k_\ell f_{\lambda\lambda'}(|k|,\Delta)=0.
 \label{eq:uszero}
\end{equation}
The magnetic curl annihilates the longitudinal part of the electric projector. The factors $d_\lambda$, $\partial_{q_j}d_\lambda$, and $\partial_{q_j}\Delta$, including the octet propagator matrix, leave the angular integral odd. Equation~\eqref{eq:uszero} therefore also applies to differentiated gap denominators.

The remaining source structures are summarized in Table~\ref{tab:ultrasoft}. The gaps are kept finite in this counting.
\begin{table*}[t]\centering\small
\caption{Ultrasoft source structures and their leading power counting.}\label{tab:ultrasoft}
\begin{tabular}{@{}p{0.36\textwidth}p{0.20\textwidth}p{0.38\textwidth}@{}}\toprule
Ultrasoft source structure & Earliest size & Reason at $\alpha_s^3$\\\midrule
Direct $B,E$ or differentiated electric dipole & $g^2\Delta^2$ & Common-point $BE$ angular integral is zero.\\
One electric dipole and a differentiated static gap & $g^2r(\partial_q\Delta)\Delta$ & The same vanishing $BE$ contraction.\\
Spatial derivative of an ultrasoft insertion & $g^2r\Delta^3$ & At least one extra $r\Delta\sim\alpha_s$.\\
Loop correction to a leading source or an extra ultrasoft interaction & $O(\alpha_s^4/r^2)$ & At least one additional coupling power pair.\\
Field-free octet magnetic source inside the electric-dipole cloud & $O(\alpha_s^4/r^2)$ & Its soft coefficient starts at $\alpha_s^2/r^2$; two dipoles are required to connect to the singlet.\\\bottomrule
\end{tabular}\end{table*}
A field-free magnetic matching coefficient has no one-gluon static contribution: the linear magnetic field cannot connect to an ordinary temporal line at zero frequency. Its first possible soft diagram has the magnetic insertion, two temporal attachments and a three-gluon vertex, hence order $g^4=O(\alpha_s^2)$. For the last row the dipole-cloud probability scales as $g^2r^2\Delta^2=O(\alpha_s^3)$; a mixed magnetic/coordinate response contributes at most one additional $1/(r\Delta)$, giving $O(\alpha_s^4/r^2)$. A field-free singlet magnetic expectation vanishes by time reversal. A singlet cannot couple to a decuplet by one adjoint insertion, so intermediate decuplet channels require additional vertices. Higher-order size estimates allow logarithms of the scale ratios. This completes the leading source power count under Eq.~\eqref{eq:matchinghierarchy}; logarithmic ultrasoft sensitivity can enter at the subsequent order, as in the static-energy hierarchy.

Consequently the distinct-leg symmetric source response and its soft matching coefficient coincide through the displayed order:
\begin{equation}
 \begin{gathered}
 \Sym C_{ij}^{\rm soft,[123]}
 =2c_F^{(i)}\Sym\MM_{ij}^{(g^6),[123]}+O(\alpha_s^4/r^2),\\
 i\ne j,\qquad r_{kl}>0.
 \end{gathered}
 \label{eq:matchingresult}
\end{equation}
Equation~\eqref{eq:matchingresult} gives the separated-source symmetric coefficient in the Wilson-loop scheme under Eq.~\eqref{eq:matchinghierarchy}. Its application requires zero temperature, a finite singlet--excitation gap, comparable source separations, and a perturbative ultrasoft scale. The extension to coincidence distributions or other scale hierarchies requires separate matching.
\section{Euclidean null test and a prospective lattice measurement}
\label{sec:lattice}
The same symmetric response can be defined nonperturbatively using the baryonic Wilson network,
\begin{equation}
 W_{3Q}=\frac16\epsilon_{abc}\epsilon_{a'b'c'}
 U_1^{aa'}U_2^{bb'}U_3^{cc'},
 \label{eq:latticeW}
\end{equation}
where each $U_i$ includes transport to the common endpoint junctions. Replacing a temporal segment by $U_i(T_{\rm out},t)g\mathbb B_i^a(t)U_i(t,T_{\rm in})$, and similarly for $E_j$, gives a gauge-invariant insertion numerator. We divide by the expectation value of the uninserted network and subtract the product of the one-insertion ratios. Keeping this connected subtraction explicitly is useful in a numerical implementation. Three-quark networks and two-body field-strength correlators have been studied on the lattice~\cite{Takahashi,Koma}; here the measured quantity is their symmetric Cartesian projection.

\subsection{Euclidean correlator and signed projection}
With Hamiltonian-normalized Hermitian insertions, define
\begin{equation}
 \begin{aligned}
 C_{BE}^{ab}(\tau)&=\langle\!\langle g\mathbb B_i^a(\tau)g\mathbb E_j^b(0)\rangle\!\rangle_c,\\
 C_{EB}^{ba}(\tau)&=\langle\!\langle g\mathbb E_j^b(\tau)g\mathbb B_i^a(0)\rangle\!\rangle_c.
 \end{aligned}
\end{equation}
Then the estimator in our convention is
\begin{equation}
 \MM_{ij}^{ab}=\frac1{2\ii}\int_0^\infty\dd\tau\,\tau
 \left[C_{BE}^{ab}(\tau)-C_{EB}^{ba}(\tau)\right].
 \label{eq:estimator}
\end{equation}
Only after this ordering subtraction are the Cartesian indices symmetrized. The reverse-order tensor has the electric index first; its transpose and the exchange of the source labels are distinct operations. Explicit link, clover, and Wick-rotation conventions are collected in Appendix~\ref{app:lattice}, together with the small-flow matching and finite-spacing orientation controls.

Choose an oriented frame $e_1,e_2$ in the triangle plane and $e_3=e_1\times e_2$. The two measured quantities are
\begin{equation}
 \mathcal N_{ij,\alpha}=e_3^a(\Sym\MM_{ij})^{ab}e_\alpha^b,
 \quad\alpha=1,2.
 \label{eq:nullobservable}
\end{equation}
For independent two-position response kernels rotational covariance and parity require
$\MM_{ij}^{\rm pair}=f(r_{ij})[\boldsymbol r_{ij}]_\times$, so both $\mathcal N_{ij,\alpha}$ vanish exactly in the continuum. A nonzero value directly detects three-position dependence in this source response; its Hamiltonian interpretation is discussed in Sec.~\ref{sec:physical}.

\subsection{Distance window and statistical reach}
\label{sec:feasibility}
A practical first target is a signed symmetric signal at intermediate separations, for example $0.2$--$0.6\,\mathrm{fm}$. In this exploratory window the short-distance $0.20\alpha_s^2$ suppression need not determine its magnitude; estimating that magnitude is a target for the long-distance junction calculation and the pilot measurement. The nonperturbative null test therefore has a broader range of application than a quantitative comparison with its perturbative coefficient. The latter additionally requires the hierarchy in Eq.~\eqref{eq:matchinghierarchy}, small running coupling, and all three separations larger than the flow radius. For a fixed compact shape write $\Delta_{\min}=c_\Delta(H)\alpha_s(1/r)/r$; the ultrasoft perturbative condition is $r\Lambda_{\rm QCD}\ll c_\Delta(H)\alpha_s(1/r)$. It is more restrictive than $r\Lambda_{\rm QCD}\ll1$, and should be checked for the chosen theory and geometry rather than replaced by a universal distance cutoff.

Existing calculations indicate the relevant numerical scales. Koma and Koma used $a\simeq0.093$ and $0.059\,\mathrm{fm}$ and obtained spin-dependent $Q\bar Q$ signals up to about $0.6\,\mathrm{fm}$ [Table~2 of Ref.~\cite{Koma}]. Schlosser and Wagner used $a=0.060\,\mathrm{fm}$ and 1300 configurations, with flow radius $r_f=\sqrt{8t_f}=1.8a$ [Secs.~3.1 and 4.1 of Ref.~\cite{SW}]. For their clover insertion, the overlap condition is $r\gtrsim2r_f+a=0.276\,\mathrm{fm}$ [Sec.~3.5 of Ref.~\cite{SW}]. This gives a resolution guide for the present two-insertion network. Retaining $r_f/a=1.8$ at $r=0.10$--$0.15\,\mathrm{fm}$ would require $a\lesssim0.022$--$0.033\,\mathrm{fm}$ from this condition alone. The scale hierarchy and the continuum and small-flow limits must also be checked. Eichberg and Wagner extrapolated the $Q\bar Q$ spin--orbit potentials obtained from field-strength correlators to the continuum and to zero flow time~\cite{EW}. For hybrid potentials, de Jonge \emph{et al.} extended the range of separations to about $1.25\,\mathrm{fm}$~\cite{Jonge}.

A statistics estimate should use the covariance of the signed projection. If $\widehat m_{ab},\widehat m_{ba}$ are the continued, integrated Cartesian estimates entering $\widehat q=(\widehat m_{ab}+\widehat m_{ba})/2$, then
\begin{equation}
 \operatorname{Var}(\widehat q)=\frac14\left[\operatorname{Var}(\widehat m_{ab})+\operatorname{Var}(\widehat m_{ba})
                      +2\operatorname{Cov}(\widehat m_{ab},\widehat m_{ba})\right].
 \label{eq:covsignal}
\end{equation}
The symmetry removes the pair contribution to the mean, but the variance must be measured. The two-body fit $c=0.288(7)$ in $V_2'(r)=\sigma_{v2}+c/r^2$ [Table~5 of Ref.~\cite{Koma}] indicates an achievable precision in that calculation; it combines several separations and does not determine the baryonic covariance. Suppose a pilot ensemble of $N_0$ effectively independent measurements gives relative error $\epsilon_A$ for an antisymmetric amplitude $\mathscr A$. For a fixed signed symmetric projection $\mathscr S$, define $\eta=\sigma_{\mathscr S}/\sigma_{\mathscr A}$ and $r_{\rm sig}=|\mathscr S|/|\mathscr A|$. The uncertainties include time integration, normalization, and cross-correlations. At fixed estimator efficiency, significance $z$ requires
\begin{equation}
 \frac{N_{\rm req}}{N_0}
 =\left(\frac{z\eta\epsilon_A}{r_{\rm sig}}\right)^2.
 \label{eq:samplecost}
\end{equation}
For projections along the predicted equilateral tensors, $r_{\rm sig}\simeq0.20\alpha_s^2$ at short distances. The ratio $\eta$ is determined from the pilot ensemble. Equation~\eqref{eq:samplecost} can then be used after accounting for the covariance and autocorrelation of the complete estimator.

A first calculation could use a quenched ensemble and an axis-aligned marked edge, as in Appendix~\ref{app:lattice:cubic}. Both Cartesian orderings should be measured on the same configurations. The signal is a signed component or a fixed-template amplitude; a norm has a positive noise bias at zero signal. Multilevel averaging and gradient flow provide established noise-reduction methods~\cite{Koma,SW}. Their efficiency must be assessed for the three-line estimator, together with separate spacing, flow-time, and time-window checks.

\section{Physical interpretation}
\label{sec:physical}
The first-order spectroscopic information is contained in the eigenvalues of $P_E\delta H P_E$, where $P_E$ projects onto a degenerate eigenspace of a reference Hamiltonian $H_0$. All operators at the same velocity order must be included. Since $P_E[G,H_0]P_E=0$, these eigenvalues are invariant under perturbative unitary rearrangements. Changing the Wilson-loop convention requires transforming the Hamiltonian and the source operators together. A related example is the elimination of virtual hybrids in $\Xi_c$--$\Xi_c'$ mixing, which modifies both the effective Hamiltonian and the transition current~\cite{KimMix}. Gaussian expansions of triply heavy baryon wave functions through $D$ waves~\cite{Zhou} provide a basis for evaluating the geometry kernels derived here.

Noh \emph{et al.} used a three-quark interaction to describe meson and baryon masses with a common parameter set~\cite{Noh}. The Baryons 2025 report~\cite{BaekProc} examined how the range of this interaction affects the flavor dependence of baryon masses. For the models reviewed in Ref.~\cite{PPNP}, a fitted static force fixes the common-boost row but leaves the internal spin--orbit functions undetermined. A Thomas-type completion therefore requires an additional assumption. The short-distance functions and the Euclidean correlator constrain this choice. At long distances, the string description of field insertions for a $Q\bar Q$ pair~\cite{BGMV} and the effective theory of a baryon junction~\cite{KZ} suggest a way to match the same correlator for three sources.
\section{Conclusions}
\label{sec:conclusion}
We have calculated the leading connected symmetric spin--orbit response of three heavy quarks in a color singlet at order $\alpha_s^3$. The result is given by two momentum-space functions and agrees in Feynman and Coulomb gauges. A separate same-source calculation satisfies the symmetric Ward identity. The antisymmetric row sum reproduces the derivative of the corrected static three-body potential and fixes the normalization relative to the static force. The coordinate-space representation gives the triangle-shape dependence and the distant-source limit.

The Euclidean symmetric projection has zero additive two-position background. At an equilateral triangle, its leading value is approximately $0.20\alpha_s^2$ of the antisymmetric pair response. An intermediate-distance lattice measurement of a signed component is a suitable first application. Its statistical requirements follow from the pilot covariance, while flow radius, endpoint buffers, and continuum extrapolation control systematic effects. The short-distance interpretation as a symmetric soft coefficient is specified by Eq.~\eqref{eq:matchingresult}.

Two further applications are suggested. One is the evaluation of the first-order spin-dependent matrix in $D$-wave $\Omega_{ccc}$, $\Omega_{bbb}$, and $\Omega_{ccb}$ multiplets using Gaussian-expanded wave functions and a specified Hamiltonian. The other is the calculation of the same symmetric $BE$ correlator in a Y-junction effective theory. Together with a quenched lattice calculation, these studies would relate short-distance QCD, long-distance geometry, and heavy-baryon fine structure within one source definition.
\section*{Funding}
This work received no external funding.
\section*{Data availability}
The data supporting the findings of this study are available from the author upon reasonable request.
\appendix
\section{Feynman-gauge families and triangle reductions}
\label{app:feynman}
\subsection{Four-field trees}
The insertion momenta are $\bk,\bq$ for $B_i,E_j$ and $\bp,\br$ for ordinary temporal fields, with $\bk+\bq+\bp+\br=0$. The channels are $s=(B,E)|(p,r)$, $t=(B,p)|(E,r)$, and $u=(B,r)|(E,p)$. Their spatially symmetric Feynman numerators, with the common factor four absorbed, are
\begin{align}
 \mathscr N_s&=(\bk\times\bq)\odot\bp-(\bk\times\bp)\odot(\bk+\bq),\\
 \mathscr N_t&=(\bk\times\bp)\odot\br-(\bk\times\bq)\odot\bq,
 \qquad \mathscr N_u=\mathscr N_t|_{p\leftrightarrow r}.
\end{align}
For example, in the $t$ channel use the four-momenta
$k_4=(\omega,\bk)$, $q_4=(-\omega,\bq)$, $p_4=(0,\bp)$ and $r_4=(0,\br)$.
Writing $L_4=k_4+p_4$, the two-vertex Lorentz contraction is
\begin{equation}
 \mathscr L_{m\nu}(\omega)
 =\Gamma_{m0\alpha}(k_4,p_4,-L_4)g^{\alpha\beta}
   \Gamma_{\nu0\beta}(q_4,r_4,L_4).
\end{equation}
After converting the external spatial components to Cartesian notation,
\begin{equation}
 \mathscr L_{mb}(0)=(k+2p)_m(q+2r)_b,
 \qquad \partial_\omega\mathscr L_{m0}(0)=2(q-r)_m.
\end{equation}
The electric spatial and temporal pieces have opposite propagator metric signs. Their sum before symmetrization is
\begin{equation}
 \begin{aligned}
 &[k]_\times^{am}\mathscr L_{mb}(0)
 -q_b[k]_\times^{am}\partial_\omega\mathscr L_{m0}(0)\\
 &\qquad=4\big[(k\times p)^a r^b-(k\times q)^a q^b\big].
 \end{aligned}
 \label{eq:vertexnumerator}
\end{equation}
Equation~\eqref{eq:vertexnumerator} fixes the factor four and the relative sign in $\mathscr N_t$. Denominator derivatives vanish at $\omega=0$ for this routing. The cubic vertices, ordinary vertices, response moment, and placement factorial give the normalization below.

The complete contribution is
\begin{equation}
 \begin{gathered}
 -2\ii g^6\sum_{\rm placements}f\sum_{c=s,t,u}C_c
 \intp\frac{\mathscr N_c}{k^2q^2p^2r^2L_c^2},\\
 L_s=k+q,\quad L_t=k+p,\quad L_u=k+r.
 \end{gathered}
 \label{eq:treemaster}
\end{equation}
\begin{widetext}\begin{center}\small
\begin{tabular}{@{}llllll@{}}\toprule
Ordinary sources & $k$ & $q$ & $p$ & $r$ & $f;(C_s,C_t,C_u)$\\\midrule
$(h,h)$ & $X$ & $Y$ & $\ell$ & $-P-\ell$ & $1/2;(0,1/2,1/2)$\\
$(i,h)$ & $X-\ell$ & $Y$ & $\ell$ & $-P$ & $1;(1/2,0,-1/2)$\\
$(j,h)$ & $X$ & $Y-\ell$ & $\ell$ & $-P$ & $1;(-1/2,-1/2,0)$\\\bottomrule
\end{tabular}\end{center}\end{widetext}
Boldface is omitted in the routing tables. The two repeated-source orderings have equal singlet colors. A factor $1/2!$ remains only for two identical ordinary attachments on $h$. This is consistent with connected-color exponentiation for multiple Wilson lines~\cite{Gardi}; the singlet projections are performed before integration.

\subsection{Ordered cubic-plus-exchange terms}
The nonzero three-source configurations are reduced to the five rows in Table~\ref{tab:ordered}. The cubic color is oriented as $f^{abc}$ on $(i,j,h)$. For an exchange on $(r,s)$ the connected color-time weight is
\begin{equation}
 \begin{gathered}\frac{\ii\sigma_{rs}}2\{\theta(c_r-e_r)-\theta(c_s-e_s)\},\\
 (\sigma_{ij},\sigma_{ih},\sigma_{jh})=(1,-1,1).\end{gathered}
 \label{eq:ordering}
\end{equation}
At fixed magnetic and electric times $t,0$ and ordinary cubic time $w$, integration over the free exchange endpoints gives
\begin{equation}
 \frac\ii2\big[tD_{ij}(0)-(t-w)D_{ih}(0)-wD_{jh}(0)\big].
\end{equation}
For electric insertion on the free exchange, the half-line Fourier transforms contain both $\delta(\omega)$ and principal-value terms. If $F_{ij}(\omega)=F(\omega,-\omega,0)$ and $F_{ih}(\omega)=F(\omega,0,-\omega)$ denote the even cubic propagator kernels, the relevant differences are
\begin{equation}
 \frac{D_0F_{ij}(\omega)-D(\omega)F_0}{2\omega},\qquad
 \frac{D(\omega)F_{ih}(\omega)-D_0F_{ij}(\omega)}{2\omega}.
 \label{eq:freeE}
\end{equation}
The delta-function terms cancel at zero frequency before the derivative is taken. The two cubic/free assignments cancel the ordinary-insertion factorial, leaving no additional factor of two.

\begin{table*}[t]\centering\small
\begin{tabular}{@{}lllll@{}}\toprule
Row & $(k,q,p)$ & $v$ & Feynman $w_F$ & Coulomb $w_C$\\\midrule
$c,ij$ & $(X-\ell,Y+\ell,-P)$ & $q$ & $k^{-2}+q^{-2}$ & same\\
$c,ih$ & $(X-\ell,Y,-P+\ell)$ & $q$ & $-k^{-2}$ & $-k^{-2}-\tfrac14q^{-2}$\\
$c,jh$ & $(X,Y-\ell,-P+\ell)$ & $q$ & $-q^{-2}$ & $-\tfrac34q^{-2}$\\
$f,i$ & $(X+\ell,Y-\ell,-P)$ & $\ell$ & $\tfrac12(k^{-2}+q^{-2}-\ell^{-2})$ & $\tfrac1{2k^2}$\\
$f,h$ & $(X,Y-\ell,-P+\ell)$ & $\ell$ & $\tfrac12(p^{-2}+\ell^{-2}-q^{-2})$ & $0$\\\bottomrule
\end{tabular}
\caption{Each row contributes $+\ii g^6\int_{\ell}(k\times q)\odot v\,w/(\ell^2k^2q^2p^2)$. The labels $c,f$ mean electric insertion on the cubic and on the free exchange. The Coulomb column includes the spatial part of the linear electric insertion.}
\label{tab:ordered}\end{table*}
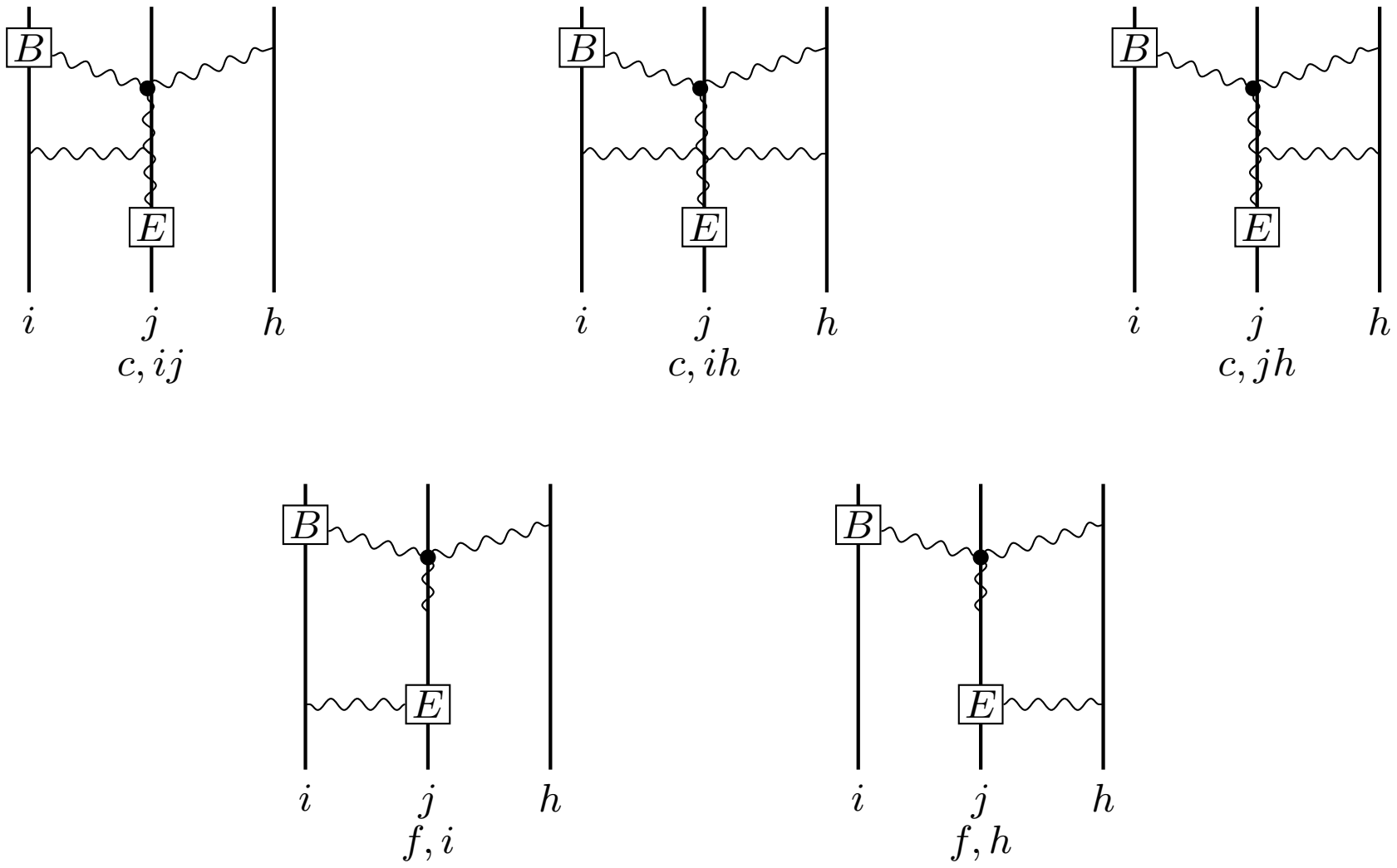
\begin{figure*}[t]\centering
\begin{tikzpicture}[x=.65cm,y=.65cm,gl/.style={decorate,decoration={snake,amplitude=.45mm,segment length=2.1mm}},ins/.style={fill=white,draw,rectangle,inner sep=1.3pt}]
\foreach \shift/\pair/\name in {0/1/{$c,ij$},4.4/2/{$c,ih$},8.8/3/{$c,jh$}}{
 \begin{scope}[xshift=\shift cm]
 \foreach \x/\lab in {0/i,1.5/j,3/h}{\draw[thick](\x,0)--(\x,3.5);\node[below]at(\x,0){$\lab$};}
 \node[ins](b)at(0,3){$B$};\node[ins](e)at(1.5,.8){$E$};\coordinate(v)at(1.45,2.5);
 \draw[gl](b)--(v);\draw[gl](e)--(v);\draw[gl](v)--(3,3);\fill(v)circle(1.8pt);
 \ifnum\pair=1\draw[gl](0,1.7)--(1.5,1.7);\fi
 \ifnum\pair=2\draw[gl](0,1.7)--(3,1.7);\fi
 \ifnum\pair=3\draw[gl](1.5,1.7)--(3,1.7);\fi
 \node at(1.5,-.9){\name};
 \end{scope}}
\foreach \shift/\partner/\name in {2.2/0/{$f,i$},6.6/3/{$f,h$}}{
 \begin{scope}[xshift=\shift cm,yshift=-3.8cm]
 \foreach \x/\lab in {0/i,1.5/j,3/h}{\draw[thick](\x,0)--(\x,3.5);\node[below]at(\x,0){$\lab$};}
 \node[ins](b)at(0,3){$B$};\node[ins](e)at(1.5,.8){$E$};\coordinate(v)at(1.5,2.6);
 \draw[gl](b)--(v);\draw[gl](v)--(1.5,1.8);\draw[gl](v)--(3,3);\fill(v)circle(1.8pt);
 \draw[gl](e)--(\partner,.8);\node at(1.5,-.9){\name};
 \end{scope}}
\end{tikzpicture}
\caption{The five contributing $T$ placements in Table~\ref{tab:ordered}. In the lower panels, $E_j$ lies on the free exchange. The heights indicate source incidence only; all time orderings are integrated with the weight in Eq.~\eqref{eq:ordering}.}
\label{fig:Tfive}
\end{figure*}
The five Feynman rows sum to
\begin{equation}
 \begin{gathered}
 A_T=\frac1{16K^3QR^3},\qquad B_T=\frac{K^2+3Q^2-3R^2}{32K^3Q^3R^3},\\
 \Sym\widetilde\MM_T=+\ii g^6\bN\odot(A_T\bX+B_T\bY).
 \end{gathered}
\end{equation}

The individual coefficients in the $+\ii g^6$ convention are
\begin{widetext}
\begin{align}
 A_{c,ij}&=\frac{(K+Q)^2+QR}{16K^3QR^3\Sigma^2},&
 B_{c,ij}&=\frac1{16K^3QR^3}+\frac{K+2Q+R}{16KQ^3R^2\Sigma^2},\\
 A_{c,ih}&=0,&B_{c,ih}&=-\frac1{16K^3Q^3R},\\
 A_{c,jh}&=\frac1{16K^3QR\Sigma^2},&
 B_{c,jh}&=-\frac{\Sigma+Q}{16K^2Q^3R\Sigma^2},\\
 A_{f,i}&=\frac{R^2+2KR-(K+Q)^2}{32K^3QR^3\Sigma^2},&
 B_{f,i}&=\frac{(K+Q)^2-2QR-R^2}{32KQ^3R^3\Sigma^2},\\
 A_{f,h}&=\frac{(K+Q)(\Sigma+R)-R^2}{32K^3QR^3\Sigma^2},&
 B_{f,h}&=\frac{\Sigma+Q}{16K^2Q^3R\Sigma^2}
              +\frac{Q^2-R^2}{32K^3Q^3R^3}.
 \label{eq:orderedclosed}
\end{align}
\end{widetext}
The perimeter denominators cancel in their sum. Combining the ordered and four-field families gives Eqs.~\eqref{eq:A}--\eqref{eq:B}.

\subsection{Source inventory}
For fixed distinct insertion sources there are 24 three-source placements of one cubic correlator and one free exchange. Their classification is
\begin{table*}[t]\centering
\caption{Source-incidence classes in the ordered cubic-plus-exchange sector.}
\begin{tabular}{@{}p{0.44\textwidth}cp{0.42\textwidth}@{}}\toprule
Class & Number & Connected symmetric bulk contribution\\\midrule
$T$: cubic on three sources & 5 & The five rows of Table~\ref{tab:ordered}.\\
$R$: repeated cubic source linked to the third & 5 & Nonzero connected color; zero symmetric tensor as evaluated below.\\
$C$: exchange linked through the singly occupied cubic source & 5 & Removed by the factorized product in the singlet logarithm.\\
$S$: cubic on three sources with a self-exchange & 4 & Zero singlet color.\\
$D$: disjoint cubic and exchange source sets & 5 & Removed by the logarithmic product subtraction.\\\bottomrule
\end{tabular}\end{table*}
\begin{table*}[t]\centering\small
\begin{tabular}{@{}ccc@{\qquad}ccc@{}}\toprule
\multicolumn{3}{c}{$E_j$ on cubic}&\multicolumn{3}{c}{$E_j$ on exchange}\\
Third cubic source&Exchange pair&Class&Exchange partner&Cubic ordinary pair&Class\\\midrule
$h$&$i,i$&$S$&$h$&$i,i$&$D$\\
$h$&$i,j$&$T$&$h$&$i,j$&$C$\\
$h$&$i,h$&$T$&$h$&$i,h$&$C$\\
$h$&$j,j$&$S$&$h$&$j,j$&$R$\\
$h$&$j,h$&$T$&$h$&$j,h$&$T$\\
$h$&$h,h$&$S$&$h$&$h,h$&$R$\\
$i$&$i,h$&$R$&$i$&$i,h$&$R$\\
$i$&$j,h$&$C$&$i$&$j,h$&$T$\\
$i$&$h,h$&$D$&$i$&$h,h$&$C$\\
$j$&$i,h$&$C$&$j$&$i,h$&$D$\\
$j$&$j,h$&$R$&$j$&$j,h$&$S$\\
$j$&$h,h$&$D$&$j$&$h,h$&$D$\\\bottomrule
\end{tabular}
\caption{The complete 24-placement inventory for one cubic correlator and one additional free exchange. Pairs of ordinary sources are unordered labels; the Wilson expansion, not the table, fixes their factorials. Class letters label graph incidence only and are distinct from momentum norms and tensor coefficients.}
\label{tab:placements}
\end{table*}
The inventory specifies source placements; their weights follow from the Wilson expansion. In the remaining Feynman-gauge diagrams at order $g^6$, Gaussian and propagator-dressed pairs are antisymmetric after the magnetic curl or vanish. Nonlinear cubic-plus-pair insertions have the same property. Terms with one generator on each source carry the standard singlet-zero $f^{abc}$ color. These individual cancellations are gauge dependent. The Coulomb-gauge calculation retains the projected linear and nonlinear terms explicitly.

\subsection{An explicit null integral for the repeated-source class}
The five color-allowed $3+1+1$ placements have a cubic subdiagram on only two spatial positions. An explicit representative of its symmetric tensor at fixed frequencies is
\begin{equation}
 \Sym\int_{\ell}
 \frac{(\bl\times\mathbf p)^a(p-\ell)^b}
 {\big(\ell^2+\Omega_1^2\big)\big((\mathbf p-\bl)^2+\Omega_2^2\big)}=0.
 \label{eq:Rzero}
\end{equation}
After Feynman parametrization, set $\bl=\mathbf z+x\mathbf p$. The mean cross product vanishes, as do terms odd in $z$. The quadratic moment is proportional to $\epsilon^{amb}p_m$ and is antisymmetric. The symmetric integrand is therefore zero for every parameter value in dimensional continuation. Scalar ordering weights and the extra temporal exchange preserve this result. If $E$ lies on the free exchange, the cubic $BA_0A_0$ subdiagram vanishes because a single polar separation cannot form an axial vector. Equation~\eqref{eq:Rzero} applies to the Feynman-gauge organization; Coulomb projectors redistribute the individual contributions.

\subsection{Scalar and tensor reductions}
The loop integrations are performed with the source momenta held fixed. Useful master moments for the denominators $\ell^2(\ell+X)^2(\ell+P)^2$ are
\begin{align}
 I_0&=\frac1{8KQR},\qquad I_{\ell}=-\frac{X}{8KQ\Sigma}-\frac{P}{8QR\Sigma},\\
 I_{\ell\ell}&=\frac{\mathbf1}{16\Sigma}
 +\frac{K+Q+2R}{16KQ\Sigma^2}X\otimes X\nonumber\\
 &\quad+\frac{X\otimes P+P\otimes X}{16Q\Sigma^2}
 +\frac{2K+Q+R}{16QR\Sigma^2}P\otimes P.
 \label{eq:moments}
\end{align}
Contractions with $X$ and $P$, together with $\operatorname{tr} I_{\ell\ell}=1/(8Q)$, reduce these expressions to the scalar triangle and the bubble $1/(8|p|)$.
For example the repeated-spectator tree contains
\begin{equation}
 J^{ab}=\int_\ell
 \frac{(X\times\ell)^a(-P-\ell)^b-(X\times Y)^aY^b}
 {\ell^2(\ell+X)^2(\ell+P)^2}.
\end{equation}
Its symmetric part is
\begin{equation}
 \begin{aligned}
 \Sym J=N\odot\bigg[&\frac{X}{16R\Sigma^2}\\
 &+\left(\frac1{16R\Sigma^2}+\frac1{16Q\Sigma^2}-\frac1{8KQR}\right)Y\bigg].
 \end{aligned}
\end{equation}
The other two tree placements give
\begin{align}
 A_h&=\frac1{16R\Sigma^2},& B_h&=A_h+\frac1{16Q\Sigma^2}-I_0,\\
 A_i&=\frac1{8K\Sigma^2},& B_i&=\frac{K^2+KQ+KR+QR+R^2}{8KQR\Sigma^2},\\
 A_j&=A_h-I_0,& B_j&=B_h.
\end{align}
Thus the four-field family in the $-\ii g^6$ convention is
\begin{equation}
 (A_4,B_4)=\frac{(A_h,B_h)}{K^2Q^2}
 +\frac{(A_i,B_i)}{Q^2R^2}-\frac{(A_j,B_j)}{K^2R^2}.
\end{equation}
Subtracting the ordered family gives $(A_{\rm b},B_{\rm b})=(A_4-A_T,B_4-B_T)$.

A second integration method keeps the numerator polynomial $\mathscr P(\ell)$ under Feynman parametrization. With $\nu=\sum_e\nu_e$, shifted mean $\bar\ell$, and the usual quadratic form $\Delta$, the finite Gaussian-moment expansion is
\begin{align}
 I[\mathscr P]={}&\frac{\Gamma(\nu-3/2)}{(4\pi)^{3/2}\prod_e\Gamma(\nu_e)}
 \int_\Delta\dd\alpha\prod_e\alpha_e^{\nu_e-1}\Delta^{3/2-\nu}\nonumber\\
 &\times\sum_{n\ge0}
 \frac{\Delta^n(\nabla_\ell^2)^n\mathscr P(\bar\ell)}
 {4^n n!\prod_{j=1}^n(\nu-3/2-j)}.
 \label{eq:gaussianmoment}
\end{align}
The sum terminates at half the polynomial degree. Direct parameter integration and the integration-by-parts reduction give independent evaluations of the regulated integrals. We use the same dimensional-continuation prescription before shifting loop momenta. Angular-odd terms then vanish by symmetric integration. A common small-mass regulator provides a second check of the nonlocal coefficients when its local terms are matched consistently.
\section{Coulomb-minus-Feynman routed numerators and coefficients}
\label{app:gauge}
Table~\ref{tab:gauge} illustrates the analytic cancellation at one momentum configuration; the formulas below retain the full geometry dependence.
\begin{table*}[t]\centering
\begin{tabular}{@{}lrr@{}}\toprule
Coulomb minus Feynman family & $\delta A$ & $\delta B$\\\midrule
$s$-channel tree differences & $+0.0087603151841$ & $+0.0110485434560$\\
$t,u$-channel tree differences & $+0.0091529130879$ & $-0.0059168696319$\\
Quartic contact & $0$ & $+0.0103783369121$\\
Ordered exchanges & $-0.0131741523517$ & $-0.0062421083846$\\
Nonlinear electric insertion & $-0.0028434455522$ & $+0.0015030324643$\\
Nonlinear magnetic insertion & $-0.0018956303681$ & $-0.0107709348159$\\\midrule
Exact total & $0$ & $0$\\\bottomrule
\end{tabular}
\caption{All entries multiply $+\ii g^6\bN\odot(\delta A\bX+\delta B\bY)$. Norms are $K=Q=1$, $R=\sqrt2$. In particular, the quartic term must be retained for the $B$ check.}
\label{tab:gauge}
\end{table*}
\subsection{Explicit differences of the linear tree numerators}
For the routing of Sec.~\ref{sec:rules}, put $L_t=k+p$, $L_s=k+q$. Direct contraction of the electric spatial projector and the internal propagator gives
\begin{align}
 \delta\mathscr N_t={}&\frac12(\bk\times\bp)\odot\bq
 \left[\frac{L_t\cdot(q-r)}{L_t^2}-\frac{q\cdot(q+2r)}{q^2}\right],\label{eq:dnt}\\
 \delta\mathscr N_s={}&\frac{q\cdot(2k+q)}{4q^2}
 [\bk\times P_{L_s}(p-r)]\odot\bq,\label{eq:dns}\\
 \delta\mathscr N_u={}&\delta\mathscr N_t|_{p\leftrightarrow r}.
\end{align}
Insert these into the same prefactor and denominator in Eq.~\eqref{eq:treemaster}. The internal-projector term that is already antisymmetric before the electric projection has been removed only after the spatial symmetrization.

The additional Coulomb quartic contribution is
\begin{equation}
 \begin{aligned}
 \delta\MM_4^{\rm contact}&=\frac{\ii g^6}{2}\sum_{\rm placements}f(C_t+C_u)\\
 &\quad\times\intp\frac{(\bk\times\bq)\odot\bq}{k^2q^4p^2r^2}.
 \end{aligned}
 \label{eq:quartic}
\end{equation}
It has zero $A$ projection, but nonzero $B$ projections
\begin{equation}
 \begin{aligned}
 B_{4,hh}&=\frac1{32K^2Q^4R},\qquad B_{4,ih}=-\frac1{64KQ^4R^2},\\
 B_{4,jh}&=-\frac1{128K^2Q^3R^2}.
 \end{aligned}
 \label{eq:quarticB}
\end{equation}
where the overall phase is $+\ii g^6$. The vanishing $A$ projection explains why checking only one scalar function would miss this contribution.

\subsection{Nonlinear insertions and their routing}
For nonlinear electric insertion the contribution is
\begin{equation}
 \delta\MM_E=-\ii g^6\sum C_E\intp
 \frac{(k\times q)\odot q}{\ell_f^2k^2q^4p^2}.
 \label{eq:Enl}
\end{equation}
\begin{widetext}\begin{center}\small
\begin{tabular}{@{}llllll@{}}\toprule
Ordinary roles & $k$ & $q$ & $p$ & $\ell_f$ & $C_E$\\\midrule
$(h,h)$ & $X$ & $Y-\ell$ & $-P+\ell$ & $\ell$ & $-1/2$\\
$(h,i)$ & $X+\ell$ & $Y-\ell$ & $-P$ & $\ell$ & $+1/2$\\
$(j,h)$ & $X$ & $\ell$ & $-X-\ell$ & $P$ & $+1/2$\\\bottomrule
\end{tabular}\end{center}\end{widetext}
The last row depends on one loop vector and has zero symmetric projection. The remaining ordinary-role assignments have zero color. The spatial cubic leg carries the electric index, and the other field at the nonlinear insertion is temporal.

For nonlinear magnetic insertion,
\begin{equation}
 \delta\MM_B=+\ii g^6\sum C_B\intp
 \frac{[(P_kp)\times q]\odot q}{k^2q^4p^2r^2}.
 \label{eq:Bnl}
\end{equation}
\begin{widetext}\begin{center}\small
\begin{tabular}{@{}llllll@{}}\toprule
Ordinary sources & $k$ & $q$ & $p$ & $r$ & $C_B$\\\midrule
$(j,h)$ & $X+\ell$ & $\ell$ & $Y-\ell$ & $-P$ & $+1/2$\\
$(i,h)$ & $P-\ell$ & $Y$ & $\ell$ & $-P$ & $-1/2$\\\bottomrule
\end{tabular}\end{center}\end{widetext}
The $(h,h)$ color vanishes. The $(i,h)$ row contributes to $B$; its direct part is $-1/(32Q^4R^3)$ in the $+\ii g^6$ convention. One magnetic field contracts with the spatial electric field, and the other joins the cubic vertex.

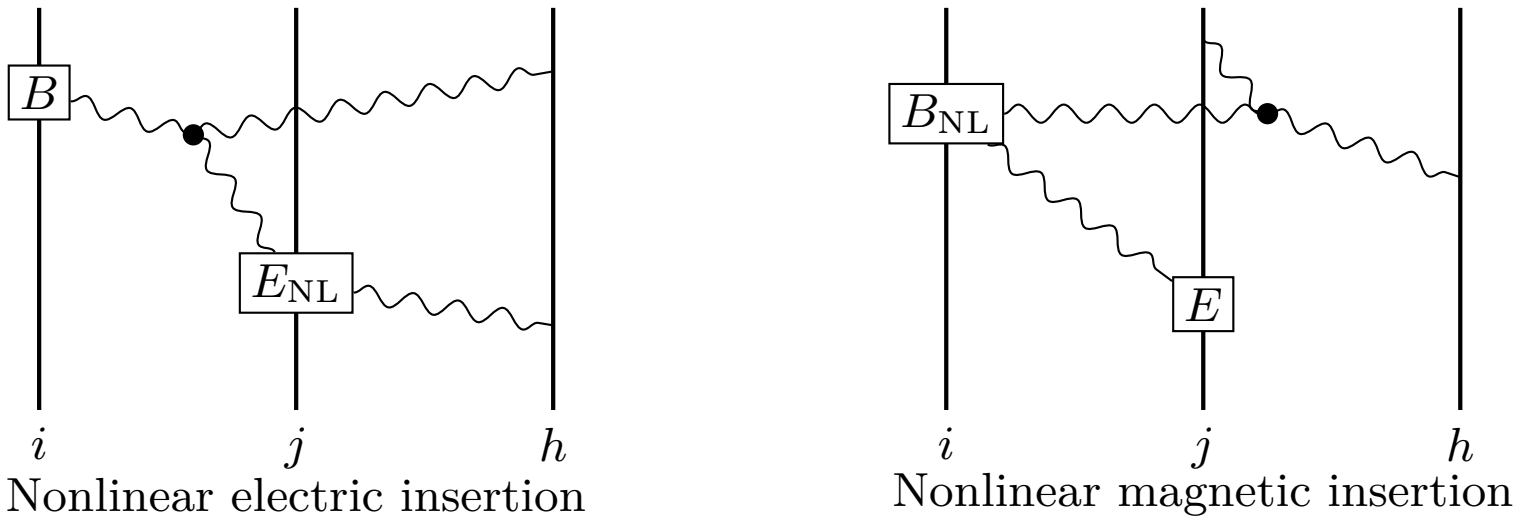
\begin{figure*}[t]\centering
\begin{tikzpicture}[x=.85cm,y=.7cm,gl/.style={decorate,decoration={snake,amplitude=.6mm,segment length=3mm}},ins/.style={draw,fill=white,rectangle,inner sep=2pt}]
\begin{scope}
\foreach \x/\lab in {0/i,2/j,4/h}{\draw[thick](\x,0)--(\x,3.8);\node[below]at(\x,0){$\lab$};}
\node[ins](b)at(0,3){$B$};\node[ins](e)at(2,1.2){$E_{\rm NL}$};\coordinate(v)at(1.2,2.6);
\draw[gl](b)--(v);\draw[gl](v)--(e);\draw[gl](v)--(4,3.2);\draw[gl](e)--(4,.8);\fill(v)circle(2pt);
\node at(2,-.8){Nonlinear electric insertion};
\end{scope}
\begin{scope}[xshift=6cm]
\foreach \x/\lab in {0/i,2/j,4/h}{\draw[thick](\x,0)--(\x,3.8);\node[below]at(\x,0){$\lab$};}
\node[ins](b)at(0,2.8){$B_{\rm NL}$};\node[ins](e)at(2,1){$E$};\coordinate(v)at(2.5,2.8);
\draw[gl](b)--(e);\draw[gl](b)--(v);\draw[gl](v)--(2,3.5);\draw[gl](v)--(4,2.2);\fill(v)circle(2pt);
\node at(2,-.8){Nonlinear magnetic insertion};
\end{scope}
\end{tikzpicture}
\caption{Nonlinear field-strength insertions in the Coulomb-gauge symmetric response. The two gluon fields meet at the square insertion. Equations~\eqref{eq:Enl} and \eqref{eq:Bnl} specify the full set of role assignments.}
\end{figure*}

\subsection{Closed coefficients of the gauge difference}
Each coefficient below multiplies $+\ii g^6\bN\odot(\delta A\bX+\delta B\bY)$. The common sign convention follows from Eqs.~\eqref{eq:dnt}--\eqref{eq:Bnl}. Their sum gives the two rational identities in Eq.~\eqref{eq:gaugeidentity}.
\subsubsection{\texorpdfstring{$s$}{s}-channel tree}
\begin{equation}
\delta A=\frac{K^{2} + 6 K Q + 6 K R + 3 Q^{2} + 6 Q R + 5 R^{2}}{128 K^{3} Q R^{3} \Sigma^{2}}.
\end{equation}
\begin{equation}
\delta B=\frac{\begin{gathered}4 K^{4} + 7 K^{3} Q + 6 K^{3} R + 2 K^{2} Q^{2}\\+3 K^{2} Q R + 4 K^{2} R^{2} - 3 K Q^{3} - 2 K Q^{2} R\\+K Q R^{2} + 2 K R^{3} + 3 Q^{3} R + 2 Q^{2} R^{2}\\+Q R^{3}\end{gathered}}{128 K^{2} Q^{4} R^{3} \Sigma^{2}}.
\end{equation}
\subsubsection{\texorpdfstring{$t,u$}{t,u}-channel tree}
\begin{equation}
\delta A=\frac{\left(K + Q\right) \left(K + Q + 2 R\right)}{32 K^{3} Q R^{3} \Sigma^{2}}.
\end{equation}
\begin{equation}
\delta B=\frac{\begin{gathered}2 K^{4} Q + 2 K^{4} R + 4 K^{3} Q^{2} + 7 K^{3} Q R\\+2 K^{3} R^{2} + 4 K^{2} Q^{3} + 4 K^{2} Q^{2} R - 2 K^{2} R^{3}\\+4 K Q^{4} + 3 K Q^{3} R - 4 K Q^{2} R^{2} - 7 K Q R^{3}\\- 2 K R^{4} + 2 Q^{5} + 4 Q^{4} R - 4 Q^{2} R^{3}\\- 2 Q R^{4}\end{gathered}}{64 K^{3} Q^{4} R^{3} \Sigma^{2}}.
\end{equation}
\subsubsection{Quartic contact}
\begin{equation}
\delta A=0.
\end{equation}
\begin{equation}
\delta B=\frac{- 2 K - Q + 4 R}{128 K^{2} Q^{4} R^{2}}.
\end{equation}
\subsubsection{Ordered exchange}
\begin{equation}
\delta A=\frac{- 4 K Q - 8 K R - 2 Q^{2} - 6 Q R - R^{2}}{64 K^{3} Q R^{3} \Sigma^{2}}.
\end{equation}
\begin{equation}
\delta B=\frac{\begin{gathered}- 2 K^{4} Q - 4 K^{3} Q^{2} - 2 K^{3} R^{2} - 2 K^{2} Q^{3}\\+4 K^{2} Q^{2} R - K^{2} Q R^{2} - 2 K^{2} R^{3} - 4 K Q^{4}\\- 4 K Q^{3} R - 2 K Q^{2} R^{2} + K Q R^{3} - 2 Q^{5}\\- 4 Q^{4} R + 4 Q^{2} R^{3} + 2 Q R^{4}\end{gathered}}{64 K^{3} Q^{4} R^{3} \Sigma^{2}}.
\end{equation}
\subsubsection{Nonlinear electric}
\begin{equation}
\delta A=\frac{- K^{2} - R^{2}}{32 K^{3} Q R^{3} \Sigma^{2}}.
\end{equation}
\begin{equation}
\delta B=\frac{- K^{2} R - K Q^{2} - 2 K Q R + 2 Q R^{2} + R^{3}}{32 K^{2} Q^{3} R^{3} \Sigma^{2}}.
\end{equation}
\subsubsection{Nonlinear magnetic}
\begin{equation}
\delta A=\frac{- K^{2} - 6 K Q + 2 K R - 3 Q^{2} - 2 Q R + R^{2}}{128 K^{3} Q R^{3} \Sigma^{2}}.
\end{equation}
\begin{equation}
 \delta B=\frac{\begin{gathered}-4K^3-7K^2Q-8K^2R-2KQ^2\\
 -8KQR-4KR^2+3Q^3-2Q^2R-QR^2\end{gathered}}{128KQ^4R^3\Sigma^2}.
\end{equation}
\section{Independent same-source integrands}
\label{app:diag}
\subsection{Same-source tree and ordered kernels}
For the tree use
\begin{equation}
 k=\ell,\qquad q=X-\ell,\qquad p=Y,\qquad r=-P.
\end{equation}
The two insertion orders independently give
\begin{equation}
 (C_s,C_t,C_u)_{BE}=(C_s,C_t,C_u)_{EB}=(0,1/2,1/2).
\end{equation}
There is no spectator factorial. The surviving tree integral is
\begin{equation}
 \begin{aligned}
 \Sym\widetilde\MM_{ii,\rm tree}
 &=-\ii g^6\intp\frac1{k^2q^2p^2r^2}\\
 &\quad\times\left[\frac{\mathscr N_t}{(k+p)^2}+\frac{\mathscr N_u}{(k+r)^2}\right].
 \end{aligned}
 \label{eq:diagtree}
\end{equation}

The electric insertion can instead lie on a free exchange joining $i$ to $j$ or $h$. With the cubic magnetic insertion at $t$, the electric insertion at zero, and the ordinary cubic times $w,z$, the color weights are
\begin{equation}
 \frac\ii2[\theta(t)-\theta(w-v)]\quad(ij),\qquad
 -\frac\ii2[\theta(t)-\theta(z-v)]\quad(ih).
 \label{eq:diagcolor}
\end{equation}
Direct singlet contractions in $3\otimes3\otimes3$ give zero or $+\ii/2$ for the first placement and zero or $-\ii/2$ for the second, as the exchange endpoint crosses the ordinary cubic attachment. The complete $\theta(t)$ must be retained when applying Eq.~\eqref{eq:moment}. The corresponding frequency differences are
\begin{equation}
 \frac{D(\omega)F_{ij}(\omega)-D_0F_0}{2\omega},\qquad
 -\frac{D(\omega)F_{ih}(\omega)-D_0F_0}{2\omega}.
\end{equation}
This gives the two routed integrals
\begin{equation}
 \begin{aligned}
 \Sym\widetilde\MM_{ii,ij}^{\rm ord}
 &=+\frac{\ii g^6}{2}\intp\frac{(k\times q)\odot\ell}{\ell^2k^2q^2p^2}\\
 &\quad\times\left(\frac1{k^2}+\frac1{q^2}+\frac1{\ell^2}\right),\\
 (k,q,p)&=(X-\ell,Y+\ell,-P),
 \end{aligned}\label{eq:diagij}
\end{equation}
\begin{equation}
 \begin{aligned}
 \Sym\widetilde\MM_{ii,ih}^{\rm ord}
 &=-\frac{\ii g^6}{2}\intp\frac{(k\times q)\odot\ell}{\ell^2k^2q^2p^2}\\
 &\quad\times\left(\frac1{k^2}+\frac1{p^2}+\frac1{\ell^2}\right),\\
 (k,q,p)&=(X-\ell,Y,-P+\ell).
 \end{aligned}\label{eq:diagih}
\end{equation}
Electric-on-cubic terms reduce to the two-position tensor in Eq.~\eqref{eq:Rzero}. For a self-exchange containing the electric insertion, the repeated generator word reduces to one generator and the three-source $f^{abc}$ singlet factor vanishes. Gaussian, propagator, quartic, and nonlinear terms are antisymmetric or zero in this Feynman-gauge symmetric projection. Local distributions at coincident insertion times are treated in the matching prescription.

\subsection{Analytic diagonal decomposition}
The four coefficient pairs below follow from the same-source routings, with convention $+\ii g^6\bN\odot(A_{ii}\bX+B_{ii}\bY)$. Each ordered term includes all three squared-propagator contributions in its integral.
\paragraph{Tree channel $t$}
\begin{equation}
A_{ii}=\frac{2 K^{2} + 3 K Q + 2 K R + 2 Q^{2} + 2 Q R}{16 K Q^{3} R^{3} \Sigma^{2}}.
\end{equation}
\begin{equation}
B_{ii}=\frac{2 K^{2} + 3 K Q + K R + 2 Q^{2} + 2 Q R}{16 K Q^{3} R^{3} \Sigma^{2}}.
\end{equation}
\paragraph{Tree channel $u$}
\begin{equation}
A_{ii}=\frac{-1}{16 Q^{2} R^{3} \Sigma^{2}}.
\end{equation}
\begin{equation}
B_{ii}=\frac{2 K^{2} + K Q + 3 K R + 2 Q R + 2 R^{2}}{16 K Q^{3} R^{3} \Sigma^{2}}.
\end{equation}
\paragraph{Ordered placement $ij$}
\begin{equation}
A_{ii}=\frac{1}{32 K^{3} Q R^{3}}.
\end{equation}
\begin{equation}
B_{ii}=\frac{-1}{32 K Q^{3} R^{3}}.
\end{equation}
\paragraph{Ordered placement $ih$}
\begin{equation}
A_{ii}=\frac{- K^{2} - R^{2}}{32 K^{3} Q^{3} R^{3}}.
\end{equation}
\begin{equation}
B_{ii}=\frac{-1}{32 K Q^{3} R^{3}}.
\end{equation}

The four pairs sum to $(-dD_{\rm b},K^2D_{\rm b})$, as in Eq.~\eqref{eq:diagresult}. This gives the diagonal coefficient independently of the off-diagonal Ward prediction.

\section{Coordinate reduction and the distant-source expansion}
\label{app:coordinate}
\subsection{A common nonoscillatory Schwinger formula}
Each routed Feynman contribution can be written as
\begin{equation}
 \begin{gathered}
 \ii g^6w\int\frac{\dd^3X\dd^3Y\dd^3\ell}{(2\pi)^9}
 e^{\ii Xr+\ii Ys}\\
 {}\times\frac{\sum_\beta c_\beta(a_\beta\times b_\beta)\odot c'_\beta}
 {\prod_{e=1}^{n}(v_e^2)^{\nu_e}},\qquad\sum_e\nu_e=5.
 \end{gathered}
 \label{eq:genericFT}
\end{equation}
All vectors $v_e,a,b,c'$ are linear forms in $(X,Y,\ell)$, specified by Sec.~\ref{sec:rules}. For tree terms $n=5$, $\nu_e=1$; for ordered terms $n=4$ with one squared propagator.

Introduce $\alpha_e\ge0$, $\sum_e\alpha_e=1$, and the $3\times3$ coefficient-space Gram matrix
\begin{equation}
 \begin{gathered}
 G_{mn}=\sum_e\alpha_e(v_e)_m(v_e)_n,\qquad \xi=(\br,\bs,0),\\
 \mathcal F=\sum_{mn}\xi_m\cdot(G^{-1})_{mn}\xi_n,\\
 u_a=\sum_{mn}a_m(G^{-1})_{mn}\xi_n.
 \end{gathered}
\end{equation}
For the symmetric cubic numerator the Gaussian covariance terms are spatially antisymmetric. Only the product of three means remains. The common Schwinger scale integrates analytically and gives
\begin{widetext}
\begin{equation}
 \frac{\Sym\MM_w(\br,\bs)}{\alpha_s^3}
 =\frac{3w}{8\pi\prod_e\Gamma(\nu_e)}
 \int_{\Delta_{n-1}}\!\dd\alpha\,
 \frac{\prod_e\alpha_e^{\nu_e-1}}{(\det G)^{3/2}\mathcal F^{5/2}}
 \sum_\beta c_\beta(u_{a_\beta}\times u_{b_\beta})\odot u_{c'_\beta}.
 \label{eq:Schwinger}
\end{equation}
\end{widetext}
The normalization follows from $(4\pi)^{-9/2}$, the three Gaussian means, the scale integral $\Gamma(5/2)$, and $g^6=(4\pi\alpha_s)^3$. The remaining integral is nonoscillatory: a three-dimensional simplex for ordered terms and a four-dimensional simplex for trees.

For stable evaluation near simplex corners, Cauchy--Binet gives
\begin{align}
 \det G&=\sum_{e<f<g}\alpha_e\alpha_f\alpha_g
 [v_e\cdot(v_f\times v_g)]^2,\\
 \operatorname{adj}G&=\sum_{e<f}\alpha_e\alpha_f
 (v_e\times v_f)(v_e\times v_f)^T.
\end{align}
We integrate all ordered Hepp sectors. In a sector with permutation $\pi$, set
$v_{\pi_0}=1$, $v_{\pi_j}=\prod_{a=1}^jt_a^2$ and $\alpha=v/\sum v$. The Jacobian is
\begin{equation}
 J_\pi=\frac{2^{n-1}\prod_{a=1}^{n-1}t_a^{2(n-a)-1}}{(\sum_e v_e)^n}.
\end{equation}
A tensor Gauss--Legendre rule on $0<t_a<1$ then evaluates a finite number of smooth sector integrals.

\begin{table*}[t]\centering\small
\begin{tabular}{@{}lc@{}}\toprule
Equilateral comparison & Coefficient multiplying $\alpha_s^2$\\\midrule
$|W_{123}^{(3)}|/|V_{\rm pair}^{\rm LO}|$ & $0.1720831$\\
$\|\Sym\MM_{ij}^{(6)}\|_F/\|\MM_{ij}^{\rm LO}\|_F$ & $0.1989537$\\\bottomrule
\end{tabular}
\caption{Precision coefficients underlying the rounded comparisons in Eq.~\eqref{eq:staticresponsecomparison}. Both ratios use the conventions and the leading denominators specified in the main text.}
\label{tab:precisionratios}
\end{table*}

\subsection{A distant-source asymptote at fixed perturbative order}
\label{sec:cluster}
Keep the magnetic source and the spectator at fixed nonzero separation
$r=x_i-x_h$ and move the electric source to $s=x_j-x_h$, with
$d_s=|s|\gg |r|$. This is a hierarchy of geometries in the order-$\alpha_s^3$ coefficient. Its perturbative physical domain can be chosen as
$|r|\ll d_s\ll\Lambda_{\rm QCD}^{-1}$, with logarithms of the ratio not large enough to require resummation. It is not an extrapolation of weak-coupling QCD into the confining regime.

The leading $Y$-soft limits of the scalar functions are
\begin{equation}
 \begin{gathered}
 \lim_{Q\to0}Q^2 A_{\rm b}=\frac{3}{64K^5},\quad
 \lim_{Q\to0}Q^3 B_{\rm b}=\frac{3}{64K^4},\\
 R=|X+Y|\longrightarrow K.
 \end{gathered}
 \label{eq:softab}
\end{equation}
At leading order the symmetric momentum kernel is thus
\begin{equation}
 -\frac{3\ii g^6}{64}\left[
 \frac{(X\times Y)\odot X}{K^5Q^2}
 +\frac{(X\times Y)\odot Y}{K^4Q^3}\right].
 \label{eq:softkernel}
\end{equation}
The required scalar transforms, defined by the same analytic-continuation prescription and modulo local or subtraction terms, are
\begin{align}
 I_2(s)&=\int\frac{\dd^3Y}{(2\pi)^3}\frac{e^{\ii Ys}}{Q^2}
       =\frac1{4\pi |s|},&
 I_3(s)&=-\frac{\ln(\mu|s|)}{2\pi^2},\\
 I_4(r)&=-\frac{|r|}{8\pi},&
 I_5(r)&=\frac{|r|^2\ln(\mu|r|)}{12\pi^2}.
 \label{eq:clusterFT}
\end{align}
The subtraction constants in $I_3$ and the isotropic quadratic subtraction in $I_5$ either differentiate to zero or give an antisymmetric epsilon tensor. They therefore drop out of the symmetric answer at $r,s\ne0$.
For example,
\begin{align}
 -\partial_{r_l}\partial_{r_b}I_5
 &=-\frac{r_lr_b}{6\pi^2|r|^2}+\delta_{lb}f(|r|),\\
 -\ii\partial_{s_m}I_2&=\frac{\ii s_m}{4\pi|s|^3},\nonumber\\
 -\ii\partial_{r_l}I_4&=\frac{\ii r_l}{8\pi|r|},\\
 -\partial_{s_m}\partial_{s_b}I_3
 &=\frac{\delta_{mb}}{2\pi^2|s|^2}-\frac{s_ms_b}{\pi^2|s|^4}.\nonumber
\end{align}
Contracting with $\epsilon^{alm}$, symmetrizing $a,b$, and using $g^6=(4\pi)^3\alpha_s^3$ gives
\begin{equation}
 \Sym\MM_{ij}(r,s)=
 -\frac{\alpha_s^3}{8d_s^2}
 (\widehat r\times\widehat s)\odot
 (\widehat r+3\widehat s)+o(d_s^{-2}).
 \label{eq:cluster}
\end{equation}
The two terms of Eq.~\eqref{eq:softkernel} respectively produce the coefficients $1$ and $3$ in this expression.

The common-soft region $X,Y=O(d_s^{-1})$ must be included. At leading order its $Xr$ phase is unity, so only the vector $s$ remains. The symmetric axial--polar tensor therefore vanishes. The first nonzero term contains the short vector $r$ and is suppressed. This expansion also includes the overlapping $K=0$ and $R=0$ regions. Equation~\eqref{eq:cluster} consequently follows from the region analysis rather than a uniform expansion of the full Fourier integrand.

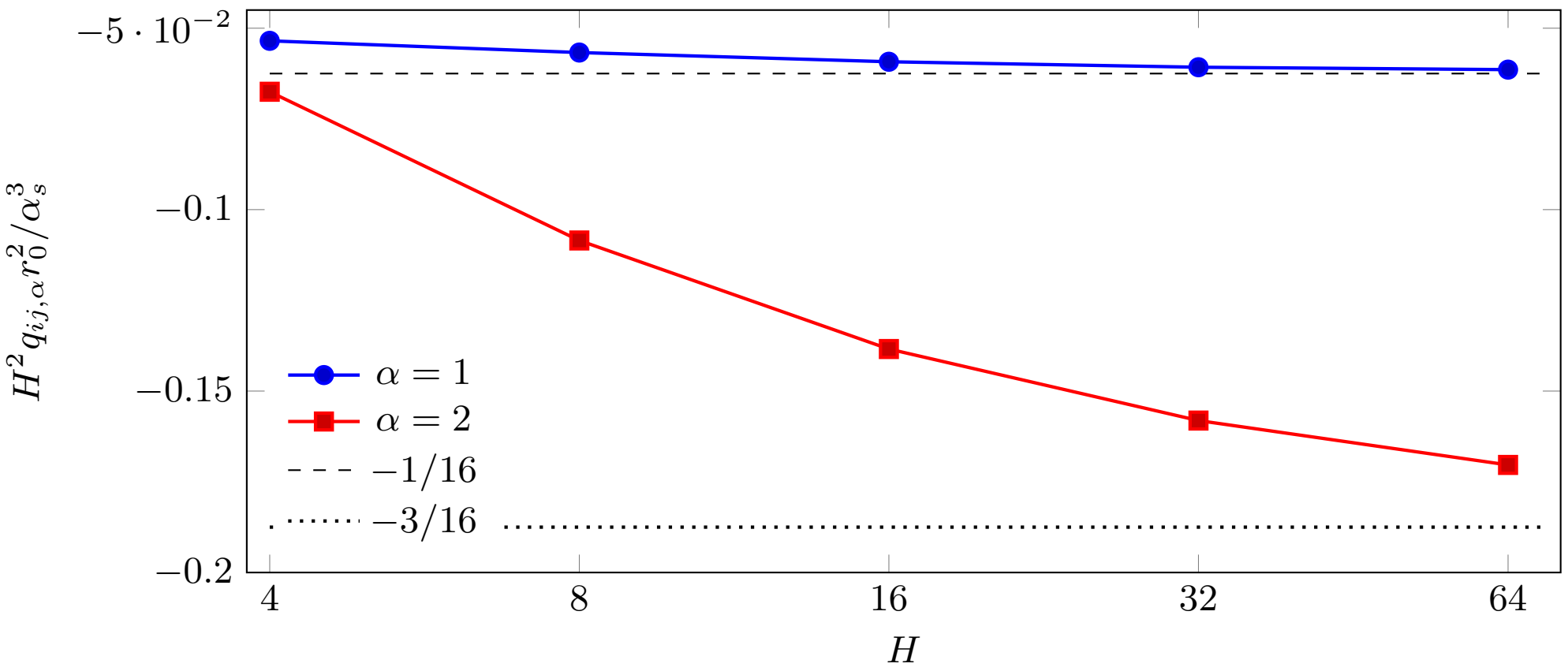
\begin{figure*}[t]\centering
\begin{tikzpicture}
\begin{semilogxaxis}[width=12.6cm,height=6.3cm,xlabel={$H$},ylabel={$H^2 q_{ij,\alpha} r_0^2/\alpha_s^3$},xmin=3.8,xmax=72,ymin=-.2,ymax=-.045,xtick={4,8,16,32,64},xticklabels={4,8,16,32,64},legend style={at={(.02,.03)},anchor=south west,font=\small,draw=none},grid=none]
\addplot+[mark=*,thick] coordinates {(4,-.0534817) (8,-.0567109) (16,-.0592494) (32,-.0607597) (64,-.0614205)};
\addlegendentry{$\alpha=1$}
\addplot+[mark=square*,thick] coordinates {(4,-.0675171) (8,-.1085023) (16,-.1384127) (32,-.1581300) (64,-.1703552)};
\addlegendentry{$\alpha=2$}
\addplot[black,dashed,domain=4:70] {-1/16};
\addlegendentry{$-1/16$}
\addplot[black,dotted,domain=4:70,thick] {-3/16};
\addlegendentry{$-3/16$}
\end{semilogxaxis}
\end{tikzpicture}
\caption{The full coordinate integral approaches the two analytic coefficients in Eq.~\eqref{eq:clustercomponents}. Lines connecting the numerical points are guides to the eye. All distances may be uniformly rescaled to keep the hierarchy in the short-distance regime.}
\label{fig:cluster}
\end{figure*}

For the isosceles coordinates in Eq.~\eqref{eq:geometry},
\begin{equation}
 \lim_{H\to\infty}H^2\frac{r_0^2}{\alpha_s^3}
 (q_{ij,1},q_{ij,2})=
 \left(-\frac1{16},-\frac3{16}\right).
 \label{eq:clustercomponents}
\end{equation}
The unexpanded parameter integral approaches these constants as shown in Table~\ref{tab:cluster} and Fig.~\ref{fig:cluster}. The subleading geometric dependence is especially visible in the second component.

\begin{table*}[t]\centering\small
\begin{tabular}{@{}rrrr@{}}\toprule
$H$ & $H^2q_{ij,1}r_0^2/\alpha_s^3$ & $H^2q_{ij,2}r_0^2/\alpha_s^3$ & Largest 18-to-20 change\\\midrule
$8$ & $-0.0567$ & $-0.1085$ & ---\\
$16$ & $-0.0593$ & $-0.1384$ & ---\\
$32$ & $-0.06076$ & $-0.15813$ & $8.4\times10^{-5}$\\
$64$ & $-0.0614$ & $-0.1704$ & $6.7\times10^{-4}$\\
$\infty$ & $-0.0625$ & $-0.1875$ & Analytic\\\bottomrule
\end{tabular}
\caption{Approach to the distant-source limit. The first two rows use 14-point sector quadrature; the next two use 20 points. The last column gives the largest change in a scaled component when 18 points are replaced by 20. The increasingly hierarchical geometry requires higher quadrature order, and the displayed digits reflect this limitation.}
\label{tab:cluster}
\end{table*}

\section{Antisymmetric kernels, ordering and individual functions}
\label{app:antisymmetric}
\subsection{Full Cartesian numerators}
An antisymmetric matrix is conveniently specified by its axial dual. Our convention gives
\begin{equation}
 \Asym\big[(\mathbf a\times\mathbf b)\otimes\mathbf c\big]
 =\frac12\big[\mathbf a(\mathbf b\cdot\mathbf c)
                    -\mathbf b(\mathbf a\cdot\mathbf c)\big]_\times.
 \label{eq:axialdual}
\end{equation}
We perform this projection before integration. The resulting loop vectors are reduced on $\bX,\bY$; the normal component integrates to zero. Their scalar products reduce to the same triangle and bubble integrals used above.

For the four-field trees, let $k+q+p+r=0$, with $k$ on the magnetic insertion, $q$ on the electric insertion, and $p,r$ on the two ordinary vertices. The full numerators, including the pieces removed by the earlier symmetric projection, are
\begin{align}
 \mathsf N_s={}&\frac14[\bk]_\times(\bk-\bq)\cdot(\bp-\br)\nonumber\\
 &+(\bk\times\bq)\otimes\bp-(\bk\times\bp)\otimes(\bk+\bq),\nonumber\\
 \mathsf N_t={}&(\bk\times\bp)\otimes\br-(\bk\times\bq)\otimes\bq,\nonumber\\
 \mathsf N_u={}&\mathsf N_t\big|_{p\leftrightarrow r}.
 \label{eq:fulltreenum}
\end{align}
For a source placement with ordinary-vertex factor $\nu$ and colors $C_s,C_t,C_u$, the contribution is
\begin{equation}
 \begin{gathered}
 -2\ii g^6\nu\intp\sum_{c=s,t,u}
 \frac{C_c\mathsf N_c}{k^2q^2p^2r^2L_c^2},\\
 (L_s,L_t,L_u)=(k+q,k+p,k+r).
 \end{gathered}
 \label{eq:fulltreepref}
\end{equation}
The quartic contact contributes an additional antisymmetric matrix,
\begin{equation}
 -\frac{\ii g^6\nu}{2}(C_t+C_u)
 \intp\frac{[\bk]_\times}{k^2q^2p^2r^2}.
 \label{eq:fullquartic}
\end{equation}
Equations~\eqref{eq:fulltreenum}--\eqref{eq:fullquartic} use the source routings and color factors of Secs.~\ref{sec:rules} and \ref{sec:diag}, including the repeated magnetic--electric source. For $E_i$, the routing is $k=\ell$, $q=X-\ell$, $p=Y$, $r=-P$, with $\nu=1$ and $(C_s,C_t,C_u)=(0,1/2,1/2)$. Direct contraction of the two three-gluon vertices in the $(+---)$ metric reproduces all three Cartesian numerators.

The electric spatial component is also essential in the ordered cubic-plus-exchange sector. Give the cubic fields energies $(\alpha,\beta,-\alpha-\beta)$ and spatial momenta $(k,q,p)$. Combining the temporal and spatial electric fields before taking the frequency derivative gives the cubic tensor
\begin{equation}
 \frac{2g^4\left\{(\bk\times\bq)\otimes\bq
        +\tfrac12\beta(\alpha-\beta)[\bk]_\times\right\}}
 { (\alpha^2-k^2)(\beta^2-q^2)[(\alpha+\beta)^2-p^2]}.
 \label{eq:fullcubic}
\end{equation}
The second term is purely antisymmetric and was absent from the symmetric calculation. Its energy dependence contributes at precisely the order selected by the time moment and the line-ordering weight.

\subsection{Ordered cubic graphs, including the two-position class}
Place $B_i$ at time $t$, the electric insertion at zero, and the ordinary cubic vertex at $w$. After integrating the two endpoints of the additional exchange, write its connected color--time weight as
\begin{equation}
 \ii(c_t t+c_w w)D_{00}(0,\boldsymbol\ell).
 \label{eq:ctcw}
\end{equation}
The coefficients in Table~\ref{tab:ctcw} are obtained by retaining the order of the generators on each source and subtracting the product of the lower cubic correlator and the exchange. They include the repeated-source $R$ placements. All singlet colors are evaluated exactly using the fundamental-index identity
\begin{equation}
 \begin{aligned}
 T^a_{uv}T^a_{xy}&=\frac12\left(\delta_{uy}\delta_{vx}-\frac13\delta_{uv}\delta_{xy}\right),\\
 f^{abc}&=-2\ii\left[\tr(T^aT^bT^c)-\tr(T^bT^aT^c)\right].
 \end{aligned}
 \label{eq:fierzexact}
\end{equation}
Thus the chronological calculation uses rational color coefficients, rather than numerical reconstruction of a color matrix.

\begin{table*}[t]\centering\small
\begin{tabular}{ccccc}\toprule
Electric source & Ordinary cubic source & Extra exchange & $c_t$ & $c_w$\\\midrule
$i$ & $j$ & $ih$ & $-1/2$ & $0$\\
$i$ & $h$ & $ij$ & $-1/2$ & $0$\\
$j$ & $i$ & $ih$ & $1/2$ & $-1/2$\\
$j$ & $j$ & $jh$ & $0$ & $1/2$\\
$j$ & $h$ & $ij$ & $1/2$ & $0$\\
$j$ & $h$ & $ih$ & $-1/2$ & $1/2$\\
$j$ & $h$ & $jh$ & $0$ & $-1/2$\\\bottomrule
\end{tabular}
\caption{Integrated connected weights of the cubic-electric ordered graphs. The electric-$h$ rows follow by exchanging $j,h$, hence $Y\mapsto-P$ and $Q\leftrightarrow R$. The two electric-$i$ rows are already both included. The color orientation is fixed by $(B,E,A_0)$ in Eq.~\eqref{eq:fullcubic}.}
\label{tab:ctcw}
\end{table*}

With the exchange momentum denoted by $\ell$, Eqs.~\eqref{eq:fullcubic} and \eqref{eq:ctcw} yield
\begin{equation}
 \begin{aligned}
 \widetilde\MM_{\rm ord,c}
 &=\ii g^6\intp\frac1{\ell^2k^2q^2p^2}\\
 &\quad\times\bigg\{\left(\frac{2c_t}{k^2}+\frac{2(c_t+c_w)}{q^2}\right)
                  (\bk\times\bq)\otimes\bq\\
 &\qquad-\left(2c_t+\frac32c_w\right)[\bk]_\times\bigg\}.
 \end{aligned}
 \label{eq:orderedfull}
\end{equation}
For the three-position cubic, its leg momenta are the source momentum minus the signed exchange momentum. For a cubic occupying two positions, retain one cubic leg as the loop momentum before coinciding source coordinates. The four routings needed in addition to the three-position table are
\begin{equation}
\begin{array}{c|c|c|c|c|c}
 E&A_0&\text{exchange}&k&q&p\\\hline
 i&j&ih\;(\ell_{\rm ex}=P)&\ell&-Y-\ell&Y\\
 i&h&ij\;(\ell_{\rm ex}=-Y)&\ell&P-\ell&-P\\
 j&i&ih\;(\ell_{\rm ex}=P)&\ell&Y&-Y-\ell\\
 j&j&jh\;(\ell_{\rm ex}=P)&X&\ell&-X-\ell
\end{array}
 \label{eq:Rroutes}
\end{equation}
Here the integration variable is a cubic-leg momentum, not the fixed extra-exchange momentum. The last row, for example, integrates to
\begin{equation}
 \Asym\widetilde\MM_{ij,R}^{(6)}
 =-\frac{\ii g^6}{16K^3R^2}[\bX]_\times.
 \label{eq:Rexplicit}
\end{equation}
Its temporal and spatial electric pieces separately give $+[\bX]_\times/(32K^3R^2)$ and $-3[\bX]_\times/(32K^3R^2)$ after removing $\ii g^6$. This explicit example illustrates why the two-position argument used for the symmetric sector cannot discard $R$ graphs from the antisymmetric row.

For the electric insertion on the extra exchange, the full matrices are obtained from the routed numerators in Secs.~\ref{sec:rules} and \ref{sec:diag} by replacing $\odot$ with $\otimes$. There is no spatial electric contribution to an exchange with an ordinary $A_0$ field in Feynman gauge, since $D_{0m}=0$. The same half-line frequency prescription and identical-vertex factors are retained.

\subsection{Nonlinear insertions with one cubic vertex}
The nonlinear electric and magnetic fields must now be kept even when their spatially symmetric projections vanish. Their cubic-plus-pair kernels in Feynman gauge are particularly simple:
\begin{align}
 \widetilde\MM_{E_{\rm NL},c}
 &=\ii g^6 C_E\intp
       \frac{[\bk]_\times}{\ell_f^2k^2q^2p^2},\nonumber\\
 \widetilde\MM_{B_{\rm NL},c}
 &=-\ii g^6 C_B\intp
       \frac{[(\bp-\br)/2]_\times}{k^2q^2p^2r^2}.
 \label{eq:NLfull}
\end{align}
The free-pair momentum is $\ell_f$, which need not coincide with the integration variable. The two spatial contractions in the electric graph give $\Gamma_{mn0}=-2\omega\delta_{mn}$ before the response derivative. In the magnetic graph, antisymmetrizing the two magnetic fields supplies the difference of the two temporal momenta. The factor $1/2$ in the nonlinear magnetic field is canceled by its two field assignments, whereas the response factor in Eq.~\eqref{eq:moment} remains. These conventions fix the relative signs in Eq.~\eqref{eq:NLfull}.

\begin{table*}[t]\centering\small
\begin{tabular}{ccrrrrr}\toprule
Insertion & Ordinary roles & $k$ & $q$ & $p$ & $\ell_f$ or $r$ & Color\\\midrule
$E_j^{\rm NL}$&$hh$&$X$&$Y-\ell$&$-P+\ell$&$\ell$&$-1/2$\\
$E_j^{\rm NL}$&$hi$&$X+\ell$&$Y-\ell$&$-P$&$\ell$&$1/2$\\
$E_j^{\rm NL}$&$jh$&$X$&$\ell$&$-X-\ell$&$P$&$1/2$\\
$E_i^{\rm NL}$&$jh$&$\ell$&$-\ell-Y$&$Y$&$P$&$-1/2$\\
$E_i^{\rm NL}$&$hj$&$\ell$&$P-\ell$&$-P$&$-Y$&$-1/2$\\\midrule
$B_i^{\rm NL},E_j$&$jh$&$X+\ell$&$\ell$&$Y-\ell$&$-P$&$1/2$\\
$B_i^{\rm NL},E_j$&$ih$&$P-\ell$&$Y$&$\ell$&$-P$&$-1/2$\\\bottomrule
\end{tabular}
\caption{Routings and singlet colors for Eq.~\eqref{eq:NLfull}. In the electric rows the two ordinary roles refer to the cubic and free attachments. In the magnetic rows $q$ enters the linear electric insertion; the two magnetic fields carry momenta $k,-q$. Electric-$h$ graphs follow by $Y\mapsto-P$. The surviving same-source electric rows are listed separately.}
\label{tab:NLfull}
\end{table*}

A composite two-point insertion subgraph times a spectator exchange has a connected commutator color proportional to $f^{abc}T_i^aT_j^bT_h^c$ and vanishes on the singlet. Rank-three vacuum three-point corrections have the same restriction. Propagator dressings and their counterterms do not generate an additional nonlocal three-source row: the magnetic curl removes their longitudinal part, and the remaining connected spectator color is singlet-zero. These statements use the logarithm of the source functional, rather than an individual ordering of a product diagram.

\subsection{Gaussian families and chronological cumulants}
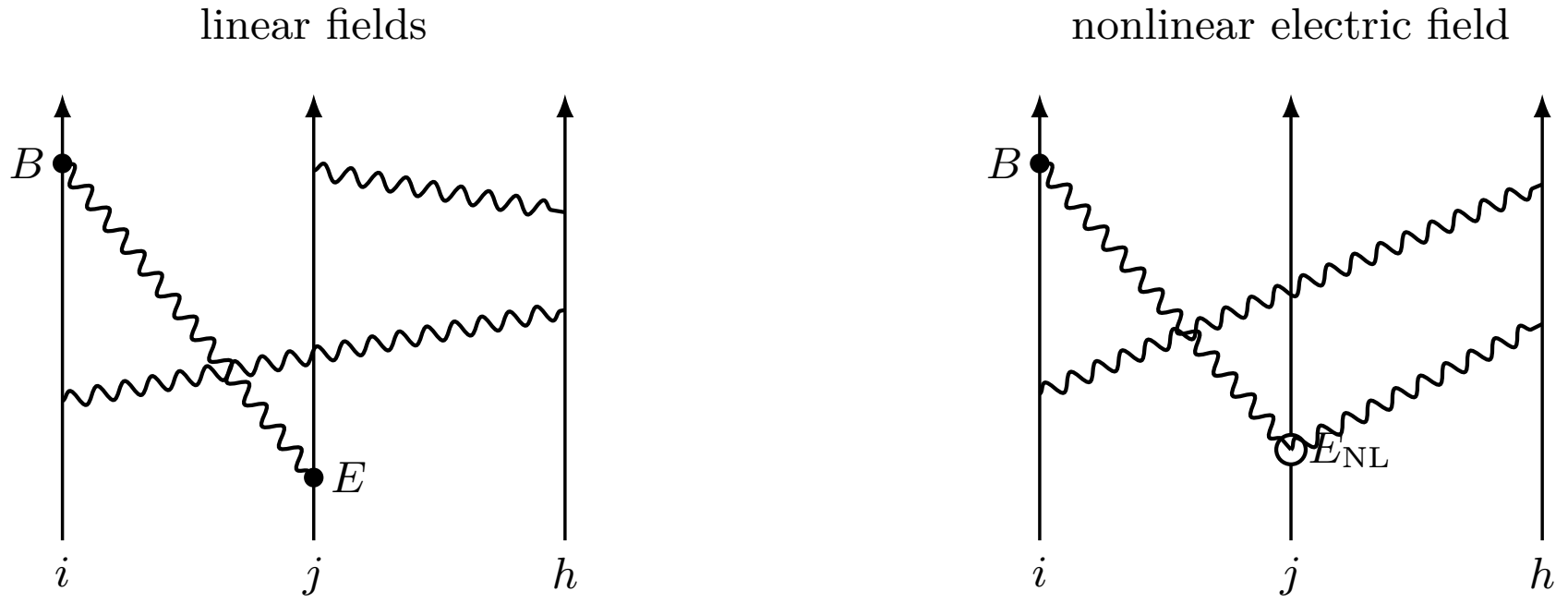
\begin{figure*}[t]\centering
\begin{tikzpicture}[x=1cm,y=1cm,thick,
 g/.style={decorate,decoration={snake,amplitude=.6mm,segment length=2mm}},
 src/.style={line width=.65pt}]
 \foreach \base/\lab in {0/{linear fields},7.0/{nonlinear electric field}}{
   \foreach \x/\s in {0/i,1.8/j,3.6/h}{
     \draw[src,-{Latex[length=1.7mm]}] (\base+\x,0)--(\base+\x,3.2);
     \node[below] at (\base+\x,0) {$\s$};}
   \node at (\base+1.8,3.7) {\small\lab};}
 \fill (0,2.7) circle(2pt); \node[left] at (0,2.7) {$B$};
 \fill (1.8,.45) circle(2pt); \node[right] at (1.8,.45) {$E$};
 \draw[g] (0,2.7)--(1.8,.45);
 \draw[g] (0,1.0)--(3.6,1.65);
 \draw[g] (1.8,2.65)--(3.6,2.35);
 \fill (7,2.7) circle(2pt); \node[left] at (7,2.7) {$B$};
 \draw[fill=white] (8.8,.65) circle(3pt); \node[right] at (8.8,.65) {$E_{\rm NL}$};
 \draw[g] (7,2.7)--(8.8,.65);
 \draw[g] (8.8,.65)--(10.6,1.55);
 \draw[g] (7,1.05)--(10.6,2.55);
\end{tikzpicture}
\caption{Representative Gaussian contributions to the antisymmetric row. The open electric vertex has two field legs but one path-ordered color generator. All chronological placements, not only the illustrated orders, enter the connected cumulant. The vertical direction represents source time.}
\label{fig:gaussianward}
\end{figure*}

A further class has no Yang--Mills vertex. Gaussian fields do not make the Wilson-line color matrices commute, so their connected contribution can survive. Two such classes are needed: a linear $BE$ contraction with two additional temporal exchanges, and a nonlinear electric insertion with two additional temporal contractions. Figure~\ref{fig:gaussianward} shows representative placements.

Consider first three propagator edges, labeled $a,b,c$, where $a$ connects $B_i(t)$ to $E_j(0)$. At fixed endpoint ordering the scalar singlet cumulant is
\begin{equation}
 C^{\log}_{abc}=C_{abc}-C_{ab}C_c-C_{ac}C_b-C_{bc}C_a
                         +2C_aC_bC_c.
 \label{eq:gausscumulant}
\end{equation}
Each $C_I$ is the color expectation value with only the edges in $I$ retained in their original order. This is the coefficient of the source derivatives of $\log\mathcal W$; replacing it by a single ``connected-looking'' graph would lose the interleavings.

A direct time integration can be organized without distributions. Continue the propagators to ordered Euclidean times and write their scalar dependence as $e^{-a|\tau|}/(2a)$, where $a$ now denotes the positive magnitude of the edge momentum. There are $6!/2=360$ chronological sectors with $E$ before $B$. For one sector, let $u_r>0$ be its five neighboring time gaps and let $\lambda_r$ be the sum of the magnitudes of the edges crossing that gap. Its time moment is
\begin{equation}
 \begin{aligned}
 &\int_{u_r>0}\!\prod_r\dd u_r\,
       \left(\sum_{r\in[E,B]}u_r\right)e^{-\sum_r\lambda_ru_r}\\
 &\qquad=\left(\sum_{r\in[E,B]}\lambda_r^{-1}\right)\prod_r\lambda_r^{-1}.
 \end{aligned}
 \label{eq:gapintegral}
\end{equation}
Sectors whose connected color is nonzero have no empty cut and hence no zero $\lambda_r$. Summing Eq.~\eqref{eq:gapintegral} with Eq.~\eqref{eq:gausscumulant} gives Table~\ref{tab:gausstime}. The magnetic curl and electric time derivative, followed by the fixed continuation of Eq.~\eqref{eq:BE}, convert a table entry to the axial kernel
\begin{equation}
 \frac{\Asym\widetilde\MM_G}{\ii g^6}
 =-\nu\intp\frac{\mathscr T(a,b,c)}{8bc}[\mathbf a]_\times.
 \label{eq:Gmaster}
\end{equation}
The absence of $1/a$ outside $\mathscr T$ is due to the electric derivative on the distinguished propagator. The table lists the identical-edge or self-edge factor $\nu$ separately.

\begin{table*}[t]\centering\small
\renewcommand{\arraystretch}{1.35}
\begin{tabular}{cccl}\toprule
Ordinary edges & $(\mathbf a,\mathbf b,\mathbf c)$ & $\nu$ & $\mathscr T(a,b,c)$\\\midrule
$ii,ih$&$(-Y,\ell,P)$&$1/2$&$4/(a^2b^3c)$\\
$ij,ih$&$(\ell,-Y-\ell,P)$&$1$&$-2(a^2+3b^2)/(a^4b^3c)$\\
$ij,jh$&$(\ell,X-\ell,P)$&$1$&$-2(a^2+3b^2)/(a^4b^3c)$\\
$ih,ih$&$(-Y,\ell,P-\ell)$&$1/2$&$-2(b^2+c^2)/(a^2b^3c^3)$\\
$ih,jh$&$(\ell,X-\ell,Y+\ell)$&$1$&$2(a^2b^2+a^2c^2+3b^2c^2)/(a^4b^3c^3)$\\
$jj,jh$&$(X,\ell,P)$&$1/2$&$4/(a^2b^3c)$\\
$jh,jh$&$(X,\ell,P-\ell)$&$1/2$&$-2(b^2+c^2)/(a^2b^3c^3)$\\\bottomrule
\end{tabular}
\caption{Connected Gaussian time kernels for distinct $B_i,E_j$ before propagator prefactors. The distinguished magnetic momentum is $\mathbf a$; $a,b,c$ in the last column are magnitudes. The triangle row has 90 nonzero chronological color sectors; each other row has 60. All other three-source placements have zero cumulant.}
\label{tab:gausstime}
\end{table*}

For example, the $ij,ih$ row gives
\begin{equation}
 \begin{aligned}
 \frac{\Asym\widetilde\MM_{G;ij,ih}}{\ii g^6}
 &=\intp[\boldsymbol\ell]_\times\\
 &\quad\times\left[\frac{1}{4\ell^2|Y+\ell|^4P^2}
       +\frac{3}{4\ell^4|Y+\ell|^2P^2}\right].
 \end{aligned}
 \label{eq:Gexample}
\end{equation}
This fixes the Gaussian sign and relative coefficient before comparison with the static potential. Self-exchange terms in Table~\ref{tab:gausstime} contain scaleless integrals in dimensional continuation. They must nevertheless be retained if a common propagator mass is used as an intermediate regulator.

For the nonlinear electric Gaussian class the two fields at $E_{\rm NL}(0)$ share a single generator. There are five ordered events and $5!/2=60$ chronological sectors. The connected color is the five-event color minus the lower $BE_{\rm NL}$ color times the added exchange. Applying Eq.~\eqref{eq:gapintegral} with four gaps gives
\begin{equation}
\begin{array}{c|c|c|c}
 \substack{E_{\rm NL}\\\text{source}}&\substack{\text{temporal}\\\text{partner}}&\substack{\text{extra}\\\text{exchange}}&\mathscr U(a,b,c)\\\hline
 i&j&ih&-4/(a^3bc)\\
 i&h&ij&-4/(a^3bc)\\
 j&i&ih&+4/(a^3bc)\\
 j&h&ij&+4/(a^3bc)\\
 j&h&ih&-4/(a^3bc)
\end{array}
 \label{eq:ENGtime}
\end{equation}
Here $a$ joins the magnetic field to the spatial electric field, $b$ joins the temporal electric field to its ordinary partner, and $c$ is the added exchange. The normalized kernel is
\begin{equation}
 \frac{\Asym\widetilde\MM_{E_{\rm NL},G}}{\ii g^6}
 =-\intp\frac{\mathscr U(a,b,c)}{8abc}[\mathbf a]_\times.
 \label{eq:ENGmaster}
\end{equation}
For the last three rows the routings $(\mathbf a,\mathbf b,\mathbf c)$ are respectively $(\ell,Y+\ell,P)$, $(\ell,P,X-\ell)$ and $(\ell,Y+\ell,X-\ell)$. Their scalar weights are $-1/2,-1/2,+1/2$ multiplying $[\mathbf a]_\times/(a^4b^2c^2)$. The electric-$i$ rows integrate to zero by oddness of the magnetic-loop momentum. Nonlinear magnetic Gaussian graphs have either an unpaired spatial field or an epsilon tensor contracted with a symmetric self-contraction, and vanish in this gauge.

\subsection{Individual antisymmetric coefficients}
The calculation also gives the separate bulk response functions. Write
\begin{equation}
 \Asym\widetilde\MM_{ij}^{(6)}
 =\ii g^6\{F(K,Q,R)[\bX]_\times+G(K,Q,R)[\bY]_\times\}.
 \label{eq:FGdef}
\end{equation}
Their closed expressions are
\begin{align}
 F&=-\frac{\mathcal F(K,Q,R)}{64K^3Q^2R^3\Sigma},\nonumber\\
 \mathcal F={}&K^3Q+2K^3R-4K^2Q^2+3K^2QR\nonumber\\
 &-K^2R^2-KQ^2R+2KQR^2-KR^3\nonumber\\
 &+3Q^4+Q^3R-3Q^2R^2-QR^3,\nonumber\\
 G&=\frac{K-Q-R}{128\mathcal D\Sigma}\Big[3K^4+6K^3Q+2K^3R\nonumber\\
 &\hspace{32mm}-4K^2R^2+(Q^2-R^2)^2\Big].
 \label{eq:FGclosed}
\end{align}
The independent same-source calculation gives
\begin{align}
 \Asym\widetilde\MM_{ii}^{(6)}
 &=\ii g^6\{F_{ii}[\bX]_\times+G_{ii}[\bY]_\times\},\nonumber\\
 F_{ii}&=-\frac{(K-Q-R)(K+Q-R)}{128\mathcal D}\nonumber\\
 &\qquad\times(3K^2+2KR-Q^2+R^2),\nonumber\\
 G_{ii}&=-\frac{(Q-R)(K-Q-R)}{32KQ^3R^3}.
 \label{eq:FGdiag}
\end{align}
For electric source $h$, the common-label coefficients are $F(K,R,Q)-G(K,R,Q)$ and $-G(K,R,Q)$. A direct source-$h$ calculation gives the same permutation. These coefficients refer to the Wilson prescription used throughout. The individual antisymmetric functions are evaluated in Feynman gauge, and their row sum is checked against the gauge-invariant static force in Sec.~\ref{sec:static}.

\begin{table}[t]\centering\small
\begin{tabular}{crr}\toprule
Insertion & $[X]_\times$ coefficient & $[Y]_\times$ coefficient\\\midrule
$i$&$0.0156250000000$&$-0.0064720869121$\\
$j$&$0.0041838586401$&$-0.0055242717280$\\
$h$&$-0.0015030324643$&$0.0119963586401$\\\midrule
Sum&$0.0183058261758$&$0$\\\bottomrule
\end{tabular}
\caption{Independent antisymmetric insertion results at $K=Q=1$, $R=\sqrt2$, after removal of $\ii g^6$. The row is parallel to $X$, although no individual off-diagonal result has that property.}
\label{tab:axlegs}
\end{table}

\section{Fermion-loop normalization check}
\label{app:lowerorder}
\subsection{The massless-fermion vacuum-polarization sector}
\label{sec:nfcheck}
Insert a massless-quark vacuum-polarization bubble into the one-gluon $BE$ kernel to check the propagator, frequency and Fourier conventions in the fermionic sector. Let $\mathcal C=T_i\cdot T_j$. The frequency-even bubble multiplies the leading kernel; its first frequency derivative at zero vanishes. In $\overline{\rm MS}$ its fermion part is
\begin{align}
 \Pi_f(k)&=\frac{\alpha_s}{4\pi}
 \left[\beta_{0f}\ln\frac{\mu^2}{k^2}+a_{1f}\right],\nonumber\\
 \beta_{0f}&=-\frac43T_Fn_f,\qquad a_{1f}=-\frac{20}{9}T_Fn_f.
 \label{eq:nfbubble}
\end{align}
The coefficients follow from $-8T_Fn_f\int_0^1\dd x\,x(1-x)
\ln[\mu^2/(k^2x(1-x))]$, using the moments $1/6$ and $-5/18$. Fourier transformation and differentiation give
\begin{equation}
 \begin{aligned}
 \delta\MM_{ij,f}&=\frac{\mathcal C\alpha_s^2}{8\pi r^2}[\hat r]_\times\\
 &\quad\times\{a_{1f}+2\beta_{0f}[\ln(\mu r)+\gamma_E-1]\}\\
 &=-\tfrac12[\nabla\delta V_f]_\times,
 \end{aligned}
 \label{eq:nfcoord}
\end{equation}
where $\delta V_f=\mathcal C\alpha_s^2
\{a_{1f}+2\beta_{0f}[\ln(\mu r)+\gamma_E]\}/(4\pi r)$.
This reproduces the fermion-vacuum-polarization sector of the two-body result~\cite{PinedaReview}, with the same frequency moment and coordinate-space derivative convention used for the three-source calculation.
\section{Lattice implementation conventions and controls}
\label{app:lattice}
We specify a lattice implementation of Eq.~\eqref{eq:estimator}, including the continuation, small-flow matching, orientation, and response-time conventions. These definitions must be used consistently with the gauge action and field insertions.
\subsection{Link, clover and continuation conventions}
\label{app:lattice:clover}
For explicit continuation, set $t=-\ii\tau$, $A_0^M=\ii A_4^E$ and $A_i^M=A_i^E$ for \emph{covariant} spatial components. With $E_M^a=F_M^{a0}$ and $B_M^a=-\epsilon^{abc}F^M_{bc}/2$, the corresponding Euclidean representatives are
\begin{equation}
 \mathbb E^a\ \widehat{=}\ \ii F^E_{4a},\qquad
 \mathbb B^a\ \widehat{=}\ -\tfrac12\epsilon^{abc}F^E_{bc}.
 \label{eq:clovercontinuation}
\end{equation}
For links $U_\mu=\exp[-\ii ag A_\mu^E]$, an oriented four-plaquette clover $Q_{\mu\nu}$ gives
$gF_{\mu\nu}^{E,\rm cl}=(Q_{\mu\nu}^\dagger-Q_{\mu\nu})_{\rm traceless}/(8\ii a^2)$.
Reversing the link or plaquette orientation changes the corresponding signs. They are fixed by reproducing Eq.~\eqref{eq:LO}. The path-integral representatives in Eq.~\eqref{eq:clovercontinuation} include the continuation factors and are distinct from the Hermitian clover matrices before continuation.

\subsection{Flow matching and a ratio free of multiplicative factors}\label{app:lattice:flow}
Flow both the network and the inserted gauge fields consistently, using the convention of Ref.~\cite{BW}. At small flow time $t_f$, define the coefficients by $\mathcal O(t_f)=c_\mathcal O(t_f,\mu)\mathcal O_{\overline{\rm MS}}(\mu)+O(t_f)$. For a single insertion on a fundamental static line the one-loop factors are
\begin{equation}
 \begin{aligned}c_B&=1+\frac{\alpha_s C_A}{4\pi}
 \ln(2\mu^2t_f e^{\gamma_E})+O(\alpha_s^2),\\
 c_E&=1+O(\alpha_s^2).\end{aligned}
 \label{eq:flowmatch}
\end{equation}
The two factors are $c_F(t_f,\mu)$ and $c_{\|\perp}(t_f,\mu)$ in Eqs.~(4.68) and (4.66) of Ref.~\cite{BW}. The convention is $\mathcal O(t_f)=c_{\mathcal O}\mathcal O_{\overline{\rm MS}}$. These factors are distinct from the hard NRQCD coefficient $c_F^{(i)}$. Endpoint, cusp, and line factors common to the numerator and denominator cancel in the normalized network. The separated interior currents supply the product $c_Bc_E$.

At fixed geometry first extrapolate $a\to0$ at fixed positive $t_f$, then remove the flow after dividing by $c_Bc_E$. Useful windows satisfy
\begin{equation}
 a\ll\sqrt{8t_f}\ll\min(r_{12},r_{23},r_{31},b),
 \label{eq:flowwindow}
\end{equation}
and the response-time cutoff is controlled separately. A finite-flow comparison must include the changes to the vertices and Wilson lines, rather than damping only the final momentum kernel. The matching factors in Eq.~\eqref{eq:flowmatch} first modify the leading symmetric numerator at order $\alpha_s^4$.

A useful accompanying quantity is
\begin{equation}
 \mathcal R_{ij}=\frac{\|\Sym\MM_{ij}\|_F}{\|\Asym\MM_{ij}\|_F}.
 \label{eq:renormratio}
\end{equation}
The multiplicative factor cancels in this ratio in the continuum small-flow expansion. Finite-flow power corrections, spacing effects, and the response-time window must still be controlled. At the equilateral geometry,
$\mathcal R_{ij}\simeq0.20\,\alpha_s^2[1+O(\alpha_s)]$; the denominator here is the full antisymmetric response, whose leading term gives the quoted constant.

\subsection{Cubic symmetry and integer-coordinate triangles}\label{app:lattice:cubic}
At finite lattice spacing, cubic symmetry can allow a symmetric two-position tensor for an off-axis separation. If a lattice symmetry $R$ fixes the marked separation, the symmetric pseudotensor obeys
\begin{equation}
 S=(\det R)R S R^T.
 \label{eq:cubicnull}
\end{equation}
Solving these six-component linear constraints gives the following exact dimensions:
\begin{widetext}\begin{center}
\begin{tabular}{ccc}\toprule
Separation direction & Little-group order & Allowed symmetric components\\\midrule
$[100]$ & 8 & 0\\
$[110]$ & 4 & 1\\
$[111]$ & 6 & 0\\\bottomrule
\end{tabular}
\end{center}\end{widetext}
For $[110]$, an allowed component is proportional to
$(-\hat x+\hat y)\odot\hat z$. Thus an equilateral triangle embedded with $[110]$ edges still requires a continuum extrapolation; high lattice symmetry alone does not remove this artifact. Cubic symmetry must also be respected by the action, orientation averaging and ground-state projection, rather than by a single finite-time connector path.

For a first measurement we suggest the right-isosceles geometry
\begin{equation}
 \begin{gathered}
 x_h=na(1,1,0),\quad x_i=na(2,0,0),\\
 x_j=0,\qquad r_0=\sqrt2na.
 \end{gathered}
 \label{eq:rightlattice}
\end{equation}
with $e_1=(1,-1,0)/\sqrt2$, $e_2=(-1,-1,0)/\sqrt2$ and $e_3=-\hat z$.
The measured pair $i,j$ is along $[100]$, so the \emph{two-position} null is protected even at finite spacing under the stated symmetry conditions. In this frame $x_i-x_h=r_0e_1$ and $x_j-x_h=r_0e_2$. Applying the same Schwinger representation as in Sec.~\ref{sec:coordinate} gives
\begin{equation}
 \frac{r_0^2}{\alpha_s^3}(\mathcal N_{ij,1},\mathcal N_{ij,2})
 =(-0.04405830966,\ 0.01316890205).
 \label{eq:rightbenchmark}
\end{equation}
Increasing the quadrature order from 12 to 18 changes these components by at most $5.6\times10^{-12}$. An equilateral geometry can also be represented exactly by $x_h=0$, $x_i=na(1,1,0)$, and $x_j=na(1,0,1)$. The axes $e_1=(1,1,0)/\sqrt2$, $e_3=(1,-1,-1)/\sqrt3$, and $e_2=e_3\times e_1$ reproduce the convention of Sec.~\ref{sec:coordinate}.

\subsection{Time integration and numerical data}\label{app:lattice:time}
For a time-local regulated transfer matrix, write
$C_{BE}^{ab}(\tau)=\sum_{n\ne0}z_n^{ab}e^{-\Delta_n\tau}$.
The finite upper limit $\tau_c$ replaces $1/\Delta_n^2$ by
$[1-(1+\Delta_n\tau_c)e^{-\Delta_n\tau_c}]/\Delta_n^2$.
With $\Delta_n\geq\Delta_{\min}>0$ and finite positive $BB,EE$ moments, Cauchy--Schwarz gives
\begin{equation}
 \begin{gathered}
 |\MM-\MM(\tau_c)|\leq
 (1+\Delta_{\min}\tau_c)e^{-\Delta_{\min}\tau_c}
 \sqrt{\mathcal X_{BB}\mathcal X_{EE}},\\
 \mathcal X_{AA}=\sum_{n\ne0}|\langle0|g\mathbb A|n\rangle|^2/\Delta_n^2.
 \end{gathered}
 \label{eq:tailbound}
\end{equation}
Four-dimensional gradient flow is nonlocal in Euclidean time. Equation~\eqref{eq:tailbound} is therefore used after the small-flow matching limit, or with time-local smearing, rather than assuming a positive transfer-matrix representation at arbitrary finite $t_f$.

The measurement consists of both field orderings and Cartesian permutations, followed by checks of endpoint buffers, the integration cutoff, and the continuum and small-flow limits. The one-gluon antisymmetric response fixes the continuation sign. A two-source measurement with the same marked edge checks discretization effects; it is not subtracted from the gauge-invariant baryonic observable. Cubic-orbit averaging reduces orientation dependence. Statistical errors are propagated through normalization and integration using their full covariance.


\end{document}